\pdfoutput=1
\documentclass[aps,prapplied,reprint,superscriptaddress,floatfix,longbibliography]{revtex4-2}

\usepackage[utf8]{inputenc}
\usepackage[T1]{fontenc}
\usepackage{lmodern}
\usepackage{amsmath,amssymb,bm}
\usepackage{graphicx}
\usepackage{xcolor}
\usepackage{microtype}
\usepackage{hyperref}
\hypersetup{colorlinks=true,linkcolor=blue!55!black,citecolor=blue!55!black,urlcolor=blue!55!black}

\graphicspath{{figures/}}

\newcommand{\um}{\mu\mathrm{m}}
\newcommand{\cmInv}{\mathrm{cm}^{-1}}
\newcommand{\kVcm}{\mathrm{kV\,cm}^{-1}}
\newcommand{\kAcm}{\mathrm{kA\,cm}^{-2}}
\newcommand{\RthUnit}{\mathrm{K\,cm}^{2}\,\mathrm{W}^{-1}}
\newcommand{\Uunit}{\mathrm{cm}^{-1}\,\mathrm{kV\,cm}^{-1}}
\newcommand{\qwsim}{\textsc{QWSim}}
\newcommand{\piodbo}{PI-ODBO}

\begin{document}

\title{QWSim: An Open-Source Framework for Quantum Transport and Operating-Domain Inverse Design of Quantum Cascade Lasers}

\author{Shengguo Yang}
\thanks{These authors contributed equally to this work.}
\affiliation{School of Artificial Intelligence and Data Science, University of Science and Technology of China, Hefei 230026, China}
\affiliation{Suzhou Institute for Advanced Research, University of Science and Technology of China, Suzhou 215123, China}
\affiliation{Suzhou Big Data \& AI Research and Engineering Center, Suzhou 215123, China}

\author{Xiaoxuan He}
\thanks{These authors contributed equally to this work.}
\affiliation{School of Artificial Intelligence and Data Science, University of Science and Technology of China, Hefei 230026, China}

\author{Jinzhe Zeng}
\email{jinzhe.zeng@ustc.edu.cn}
\affiliation{School of Artificial Intelligence and Data Science, University of Science and Technology of China, Hefei 230026, China}
\affiliation{State Key Laboratory of Precision and Intelligent Chemistry, University of Science and Technology of China, Hefei 230026, China}
\affiliation{Suzhou Institute for Advanced Research, University of Science and Technology of China, Suzhou 215123, China}
\affiliation{Suzhou Big Data \& AI Research and Engineering Center, Suzhou 215123, China}

\author{Qiangqiang Gu}
\email{guqq@ustc.edu.cn}
\affiliation{School of Artificial Intelligence and Data Science, University of Science and Technology of China, Hefei 230026, China}
\affiliation{Suzhou Institute for Advanced Research, University of Science and Technology of China, Suzhou 215123, China}
\affiliation{Suzhou Big Data \& AI Research and Engineering Center, Suzhou 215123, China}

\begin{abstract}
Inverse design of quantum cascade lasers (QCLs) often seeks to maximize optical gain at a prescribed electric field. Yet changes in epitaxial layer thickness can shift the resonant conditions for carrier injection, altering the range of biases, temperatures, and frequencies over which a device provides useful gain. Here we introduce \qwsim{}, an open-source computational framework coupling band-structure calculations, periodic nonequilibrium Green's function (NEGF) quantum transport, optical waveguide analysis, and continuous-wave electrothermal modeling with operating-domain Bayesian optimization (\piodbo{}) that adaptively samples both epitaxial structures and electric fields. In a 22-layer mid-infrared laser, two designs with nearly identical radiative figures of merit exhibit opposite changes in population inversion with increasing bias, reversing their gain ranking. Optimizing the integrated above-threshold gain across the operating range via active structure--field sampling increases its mean value by 21.5\% relative to fixed-bias optimization across eight paired trials, despite a 23.4\% reduction in gain at the nominal bias and only a 2.9\% increase in peak gain. Further calculations reveal competing requirements for thermal tolerance and operating-range coverage in strain-balanced mid-infrared lasers, and for high-temperature gain and spectral compliance in terahertz lasers. These results identify bias-dependent redistribution of gain as a design degree of freedom overlooked by single-point optimization.
\end{abstract}

\maketitle

\section{Introduction}
\label{sec:intro}

Quantum cascade lasers (QCLs) are unipolar intersubband light sources spanning the mid-infrared (mid-IR, $3$--$15\,\um$) and terahertz (THz, $1$--$5$~THz) spectral bands for spectroscopy, chemical sensing, and heterodyne imaging~\cite{kazarinov1971possibility,faist1994quantum,beck2002continuous,kohler2002terahertz,williams2007terahertz,faist2013quantum,vitiello2015quantum}. Their operation relies on aligning electronic states across adjacent periods via an applied electric field to achieve selective resonant tunneling into the upper laser level. Because a single active--injector period contains 4 to 22 nanometer-scale quantum wells and barriers, changing a layer thickness by even a fraction of a monolayer ($0.1$--$0.3$~nm) simultaneously perturbs radiative dipole matrix elements, subband lifetimes, injection alignment, and parasitic leakage~\cite{jirauschek2014modeling,wacker2013nonequilibrium}.

To address this high-dimensional design problem, QCL modeling and automated inverse design have advanced along two complementary fronts. On the modeling side, fast static $\bm{k}\cdot\bm{p}$ screening via the radiative figure of merit (FoM) $Q_L = \tau_{\mathrm{eff}}|z_{ul}|^2$~\cite{jirauschek2014modeling}, general semiconductor nanostructure solvers~\cite{birner2007nextnano}, and moderate-cost rate-equation or density-matrix models~\cite{lindskog2014comparative} have been complemented by self-consistent Born approximation nonequilibrium Green's function (SCBA-NEGF) transport, which treats coherent tunneling, collisional broadening, multi-channel scattering, and Hartree space-charge shifts without phenomenological dephasing parameters~\cite{wacker2013nonequilibrium,lee2002nonequilibrium,kubis2009theory,grange2015contrasting,sirtori1994nonparabolicity,winge2016simulating}. On the optimization side, automated search has progressed from genetic algorithms coupled to density-matrix transport~\cite{bismuto2012fully} to Bayesian optimization paired directly with NEGF simulations~\cite{franckie2020bayesian} and quantum-cascade detectors~\cite{popp2021bayesian}, alongside high-dimensional surrogate strategies such as Gaussian-process upper confidence bounds~\cite{rasmussen2006gaussian,srinivas2012information}, trust-region Bayesian optimization~\cite{eriksson2019scalable}, and multi-fidelity modeling~\cite{kennedy2000predicting,frazier2018tutorial}.

Despite these advances, two structural problems limit high-dimensional inverse design. First, because SCBA-NEGF remains orders of magnitude slower than static band diagonalization, static radiative surrogates are still widely used for screening, yet they cannot identify which transitions sustain population inversion and suffer severe distribution shift in the high-gain regions discovered by an optimizer. Second, even when full quantum transport is evaluated directly, maximizing gain at a single prescribed electric field $F_0$ ignores that epitaxial changes shift the resonant injection field itself. A structure ranked poorly at $F_0$ may provide superior gain at a neighboring bias, while real devices impose additional competing constraints---continuous-wave (CW) self-heating and thermal resistance in mid-IR lasers~\cite{beck2002continuous,bai2008room,bai2010quantum,evans2006investigation,pierscinska2021indepth}, and thermal frequency drift, waveguide thermal dissipation, and molecular-beam-epitaxy (MBE) thickness tolerances in THz lasers~\cite{evans2008thermal,kumar2009186k,khalatpour2021highpower,khalatpour2023enhanced}. Exploring these trade-offs automatically also requires a unified, open-source platform whose transport solvers remain numerically reliable across extreme layer configurations.

In this work, we introduce \qwsim{}, an open-source Python framework coupling band structure, effective-1D periodic SCBA-NEGF transport with automated numerical safeguards, optical waveguide and CW electrothermal analysis, and physics-informed operating-domain Bayesian optimization (\piodbo{}). Using \qwsim{} with a single fixed material-parameter library across mid-IR ($9.1\,\um$ and $4.6\,\um$) and THz (${\approx}4.0$~THz) benchmark structures, we validate the transport model against experimental spectral and threshold-current references, uncover a bias-driven gain-ranking reversal between designs with nearly identical static FoM, and demonstrate how active operating-domain optimization reshapes the gain--field response. Extending this framework to electrothermal CW operation and THz fabrication tolerances quantifies competing design trade-offs and isolates the specific epitaxial layers that control them.

\section{The \qwsim{} Framework and Operating-Domain Optimization}
\label{sec:framework}

\begin{figure*}[t]
  \centering
  \includegraphics[width=\textwidth]{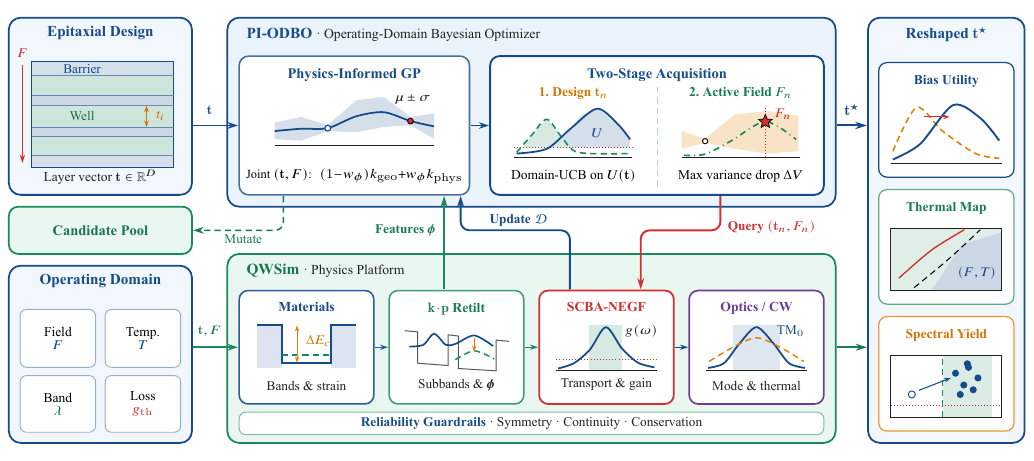}
  \caption{\textbf{Operating-domain inverse design architecture coupling \piodbo{} with the open-source \qwsim{} framework.} Left: epitaxial layer-thickness design space $\bm{t}\in\mathbb{R}^D$, adaptive candidate pool, and target operating-domain specifications (electric field $F$, temperature $T$, spectral band $\lambda$, and cavity threshold $g_{\mathrm{th}}$). Center, upper tier (\piodbo{}): joint $(\bm{t}, F)$ composite Gaussian process $(1 - w_\phi)k_{\mathrm{geo}} + w_\phi k_{\mathrm{phys}}$ feeding a two-stage Bayesian acquisition engine that selects the candidate design $\bm{t}_n$ via domain-utility upper confidence bound and the single most informative active field $F_n$ via linearized domain variance reduction ($\Delta V$). Center, lower tier (\qwsim{}): modular simulation pipeline comprising materials and strain, $\bm{k}\cdot\bm{p}$ band retilting (supplying eigenvector-sign-invariant descriptors $\bm{\phi}$), periodic SCBA-NEGF quantum transport (answering active queries $(\bm{t}_n, F_n)$ to update dataset $\mathcal{D}$), and optical waveguide / continuous-wave electrothermal evaluation, supported by numerical reliability checks. Right: reshaped optimal stack $\bm{t}^\star$ evaluated across bias utility, electrothermal $(F, T)$ maps, and spectral--fabrication margins.}
  \label{fig:framework}
\end{figure*}

\qwsim{} is designed as a modular, reusable open-source Python framework (Apache-2.0 license, built on standard NumPy and SciPy libraries) that unifies device physics and inverse design in a single workflow (Fig.~\ref{fig:framework}). Starting from a declarative layer sequence---or directly parsed literature specifications with modulation doping---the software links four computational stages: temperature- and strain-dependent material band profiles, three-band $\bm{k}\cdot\bm{p}$ subband diagonalization and band retilting, effective-1D periodic SCBA-NEGF quantum transport with self-consistent Hartree--Poisson feedback, and optical waveguide plus CW electrothermal evaluation.

To support practical device engineering as well as reproducible algorithmic research, \qwsim{} bundles validated literature reference structures spanning mid-IR, strain-balanced short-wave, and THz designs, alongside monolayer-quantization snapping and MBE growth-sheet export. The same simulation engine drives automated Bayesian optimization, Monte Carlo thickness-perturbation sweeps, command-line batch runs, and an interactive web workbench (\qwsim{} Studio) for inspecting band profiles, carrier distributions, and gain maps. On a standard workstation, a single 14-mode mid-IR SCBA-NEGF evaluation takes approximately $1.7$~s, allowing a full 24-query 22-layer optimization to complete within 1--3~min.

To formulate operating-domain design mathematically, consider a $D$-dimensional epitaxial thickness vector $\bm{t} \in \mathcal{T} \subset \mathbb{R}^D$ evaluated over an electric-field interval $\mathcal{F} = [F_{\min}, F_{\max}]$ within a target spectral passband $[\lambda_{\min}, \lambda_{\max}]$. Let $g_{\mathrm{in}}(\bm{t}, F)$ be the peak SCBA-NEGF material gain inside this passband at bias $F$, and let $g_{\mathrm{th}}$ be the cavity material threshold gain. Rather than maximizing gain at one prescribed bias $F_0$, we optimize the integrated above-threshold gain utility,
\begin{equation}
  U(\bm{t}) = \int_{F_{\min}}^{F_{\max}} \left[ g_{\mathrm{in}}(\bm{t}, F) - g_{\mathrm{th}} \right]_+ \, \mathrm{d}F = \Delta F_{\mathrm{th}}\,\bar{g}_{\mathrm{ex}},
  \label{eq:utility}
\end{equation}
where $[x]_+ = \max(x, 0)$ and $U$ carries units of $\Uunit$. The factored form makes the physical content transparent: $U(\bm{t})$ equals the total bias width $\Delta F_{\mathrm{th}}$ over which gain exceeds threshold multiplied by the mean excess gain $\bar{g}_{\mathrm{ex}}$ within that above-threshold interval. Improving $U(\bm{t})$ can therefore arise either from broadening the above-threshold bias range or from redistributing excess gain more effectively across it.

The computational challenge arises because the quantity to be optimized is an integral, whereas each transport simulation provides only a single point on the gain--field curve. Evaluating an entire bias stencil for every candidate would leave little budget for exploring a 22-dimensional epitaxial space. The central algorithmic question in \piodbo{} is therefore which electric field should be sampled for a given structure to obtain the most information about its integrated performance~\cite{kennedy2000predicting,frazier2018tutorial}.

To share statistical information across both structures and biases, \piodbo{} models the gain surface $g_{\mathrm{in}}(\bm{t}, F)$ jointly over $\mathcal{T} \times \mathcal{F}$ using an additive composite Gaussian-process kernel,
\begin{equation}
  \begin{aligned}
    k\big((\bm{t}, F), (\bm{t}', F')\big) ={}& (1 - w_\phi)\, k_{\mathrm{geo}}\big((\bm{t}, F), (\bm{t}', F')\big) \\
    &+ w_\phi\, k_{\mathrm{phys}}\big(\bm{\phi}(\bm{t}, F), \bm{\phi}(\bm{t}', F')\big),
  \end{aligned}
  \label{eq:kernel}
\end{equation}
where $k_{\mathrm{geo}}$ is a two-scale Mat\'ern-5/2 kernel on normalized thicknesses (shared isotropic layer length scale $\ell_x$) and normalized bias (length scale $\ell_F$), and $k_{\mathrm{phys}}$ is an isotropic Mat\'ern-5/2 kernel acting on a standardized five-dimensional Hamiltonian descriptor vector (clipped to $[-5, 5]$) computed without transport simulations,
\begin{equation}
  \bm{\phi}(\bm{t}, F) = \left[ O_{\mathrm{inj}},\; S_{\mathrm{KS}},\; \Delta E_{\mathrm{inj}},\; Q_{\mathrm{eff}},\; \delta_\lambda \right].
  \label{eq:phi}
\end{equation}
Letting $\bm{V}$ denote the orthogonal transformation from the periodic reduced-real-space (RRS) basis to the subband eigenbasis, $H_{+1}^{\mathrm{sub}} = \bm{V}\,H_{+1}^{\mathrm{RRS}}\,\bm{V}^{\mathrm{T}}$ denote the subband-basis interperiod coupling matrix, and $\Delta_i = |E_i - (E_u - e F L_p)|$ denote the energy detuning between subband $i$ in period~0 and the upper laser state $u$ in period~1 (with elementary charge $e$ and period length $L_p$), the dimensionless Kazarinov--Suris-inspired injection descriptor~\cite{kazarinov1971possibility} is
\begin{equation}
  S_{\mathrm{KS}} = \max_i \frac{\left|\left(H_{+1}^{\mathrm{sub}}\right)_{iu}\right|^2}{\Delta_i^2 + \gamma_0^2}, \qquad \gamma_0 = 15~\mathrm{meV},
  \tag{\ref{eq:phi}a}
  \label{eq:sks}
\end{equation}
with detuning $\Delta E_{\mathrm{inj}} = \Delta_{i^\star}$ at the maximizing subband $i^\star$. Here $\gamma_0 = 15$~meV is a fixed feature-scaling width distinct from the self-consistent scattering self-energies in SCBA-NEGF. The spatial injection overlap weights the density overlap between period-0 subbands $\rho_i^{(0)}(z)$ and the period-1 upper state $\rho_u^{(1)}(z)$ by an energy-detuning envelope,
\begin{equation}
  \begin{aligned}
    O_{\mathrm{inj}} = \max_i \Biggl[ &\left(\int \sqrt{\rho_i^{(0)}(z)\,\rho_u^{(1)}(z)}\,\mathrm{d}z\right) \\
    &\times \exp\!\left(-\frac{\Delta_i^2}{(30~\mathrm{meV})^2}\right) \Biggr],
  \end{aligned}
  \tag{\ref{eq:phi}b}
  \label{eq:oinj}
\end{equation}
where $\rho_i^{(0)}(z) = \sum_\alpha |V_{i\alpha}|^2\,\rho_\alpha^{\mathrm{RRS}}(z)$ is evaluated as the incoherent sum of RRS basis densities weighted by squared eigenstate amplitudes (normalized on the period grid). Radiative quality and spectral alignment are captured by $Q_{\mathrm{eff}} = Q_L \exp[-(\delta_\lambda / 0.14)^2]$ and $\delta_\lambda = |\lambda_{ul} - \lambda_0| / \lambda_0$. Because every descriptor depends solely on squared matrix elements and squared eigenstate amplitudes, $\bm{\phi}$ is algebraically invariant under arbitrary sign flips of real eigenvectors (verified by automated unit tests). The kernel mixing weight $w_\phi$ is selected automatically by log marginal likelihood over $\{0.0, 0.15, 0.30, 0.50, 0.75\}$, permitting pure geometric fallback ($w_\phi = 0$) whenever the descriptors do not improve marginal fit. Because \piodbo{} queries a single online transport tier combined with static Hamiltonian descriptors, it differs from multi-fidelity schemes that switch between multiple online transport tiers.

At each iteration $n$, \piodbo{} selects a candidate structure $\bm{t}_n$ from an adaptive candidate set via an upper confidence bound on the expected domain utility $U(\bm{t})$. Rather than evaluating all $M$ biases on $\bm{t}_n$, it computes the $M \times M$ posterior covariance matrix $\bm{C}$ across $\mathcal{F}$ and queries the single electric field $F_n$ maximizing the linearized posterior variance reduction of the domain integral,
\begin{equation}
  \begin{aligned}
    \Delta V_j &= \frac{\left(\bm{w}_{\mathrm{eff}}^{\mathrm{T}} \bm{C}_{:, j}\right)^2}{C_{jj} + \sigma_{\mathrm{obs}}^2}, \\
    j^\star &= \arg\max_j \Delta V_j, \qquad F_n = F_{j^\star},
  \end{aligned}
  \label{eq:acq}
\end{equation}
where $\bm{w}_{\mathrm{eff}}$ combines trapezoidal quadrature weights with the posterior probability that gain exceeds threshold, and $\sigma_{\mathrm{obs}}^2 = s_y^2 \sigma_n^2$ converts the standardized noise variance $\sigma_n^2$ to physical gain-squared units via the target standard deviation $s_y$. Exploiting off-diagonal covariance across $F$ allows one SCBA-NEGF evaluation at $(\bm{t}_n, F_n)$ to reduce uncertainty over an entire correlated bias interval. Full hyperparameter grids, acquisition floors, and timings are detailed in Appendices~\ref{app:negf} and~\ref{app:odbo}.

Because automated optimization frequently explores extreme layer configurations where numerical artifacts can masquerade as gain peaks or collapses, \qwsim{} enforces three solver reliability safeguards on every final verified structure (Fig.~S1). First, a three-period ground-state translation-symmetry check ($\Delta E_0 \le 15$~meV) with orthogonality-aware deduplication prevents missing near-degenerate eigenstates (Fig.~S1a). Second, barrier-offset regime routing ($\Delta E_c \ge 0.70$~eV) eliminates a spurious gain discontinuity caused by switching basis solvers at a fixed field (Fig.~S1b). Third, tilted conduction-band-edge Wannier--Stark bracketing removes high-bias discontinuities in deep strain-balanced wells (Fig.~S1c).

\section{Quantum Transport Model and Experimental Benchmarks}
\label{sec:validation}

\begin{figure*}[t]
  \centering
  \includegraphics[width=\textwidth]{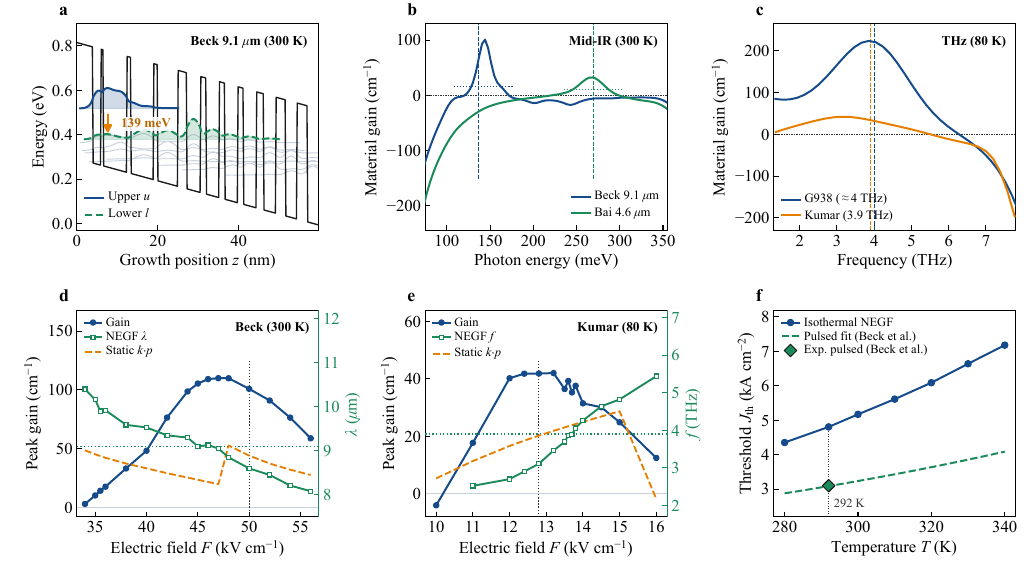}
  \caption{\textbf{Cross-regime solver validation from subband states and gain spectra to threshold current.} \textbf{(a)}~Conduction-band profile and upper ($u$) and lower ($l$) laser state densities for the mid-IR Beck $9.1\,\um$ structure at 300~K. \textbf{(b,~c)}~Calculated SCBA-NEGF gain spectra at nominal fields for mid-IR (Beck $9.1\,\um$, Bai $4.6\,\um$ at $T_e = T_{\mathrm{lat}} = 300$~K) and THz (G938 ${\approx}4$~THz, Kumar $3.9$~THz at $T_{\mathrm{lat}} = 80$~K, $T_e = 110$~K) benchmarks, with published spectral references (dashed vertical lines) and mid-IR cavity material thresholds (dotted horizontal segments in panel~b: $15.79~\cmInv$ for Beck and $10.03~\cmInv$ for Bai). \textbf{(d,~e)}~Bias sweeps for Beck (300~K) and Kumar ($T_{\mathrm{lat}} = 80$~K, $T_e = 110$~K) comparing NEGF peak gain (blue, left axis), positive-gain peak position (green squares, right axis), and static $\bm{k}\cdot\bm{p}$ transition (amber dashed, right axis) against reference fields and published lines. \textbf{(f)}~Isothermal Beck threshold current density $J_{\mathrm{th}}(T)$ compared against the 292~K pulsed measurement (diamond) and published fit (dashed) from Beck \emph{et~al.}~\cite{beck2002continuous}.}
  \label{fig:validation}
\end{figure*}

\begin{table*}[t]
\caption{Signed photon-energy deviations $E - E_{\mathrm{ref}}$ and $100(E/E_{\mathrm{ref}} - 1)$ at fixed nominal fields using the default static transition selector (10, 12, 3, 4, and 5 modes per period) and periodic SCBA-NEGF (14, 14, 6, 4, and 5 modes per period). Mid-IR stacks use $T_e = T_{\mathrm{lat}} = 300$~K, whereas the three 80~K THz benchmarks use an effective electronic temperature $T_e = T_{\mathrm{lat}} + 30~\mathrm{K} = 110$~K. The broadband comb device has no single reference line.}
\label{tab:validation}
\footnotesize
\begin{ruledtabular}
\begin{tabular}{lrrlrrrr}
Stack & $T_{\mathrm{lat}}$ & $F$ & Reference & Static $E_{ul}$ & Static dev. & NEGF $E_{\mathrm{pk}}$ & NEGF dev. \\
 & (K) & ($\kVcm$) & & (meV) & (meV, \%) & (meV) & (meV, \%) \\
\hline
Beck~\cite{beck2002continuous} & 300 & 50.0 & $9.10\,\um$ & 139.40 & $+3.15$, $+2.31$ & 144.22 & $+7.97$, $+5.85$ \\
Bai family~\cite{bai2008room,bai2010quantum} & 300 & 75.4 & $4.60\,\um$ & 270.83 & $+1.30$, $+0.48$ & 268.45 & $-1.08$, $-0.40$ \\
G938~\cite{khalatpour2023enhanced} & 80 & 24.3 & ${\approx}4.0$~THz & 17.36 & $+0.82$, $+4.94$ & 15.93 & $-0.61$, $-3.70$ \\
Kumar~\cite{kumar2009186k} & 80 & 12.8 & $3.90$~THz & 15.96 & $-0.17$, $-1.05$ & 12.86 & $-3.27$, $-20.27$ \\
Forrer~\cite{forrer2021selfstarting} & 80 & 8.0 & Broadband & 10.43 & --- & 8.84 & --- \\
\end{tabular}
\end{ruledtabular}
\end{table*}

Before optimizing epitaxial designs, we benchmark both the static three-band $\bm{k}\cdot\bm{p}$ calculation and the periodic SCBA-NEGF solver against published mid-IR and THz QCLs at fixed nominal fields, without adjusting bias to match measured wavelengths (Fig.~\ref{fig:validation} and Table~\ref{tab:validation}). The static calculation evaluates the transition energy of a single dipole-selected state pair, whereas SCBA-NEGF identifies the spectral maximum of the multi-transition material gain. Neither quantity directly determines the cavity-selected lasing line; moreover, the Bai $4.6\,\um$ value represents a device-family target and the G938 ${\approx}4.0$~THz reference is approximate (structure provenance and preset scattering parameters are summarized in Tables~S5 and~S6).

Across the four single-reference devices, the static estimate lies closer to the published reference for Beck and Kumar, whereas the SCBA-NEGF peak lies closer for Bai and G938. The resulting mean absolute deviations are $1.36$~meV ($2.20\%$) for the static selector and $3.23$~meV ($7.56\%$) for SCBA-NEGF. These fixed-bias checks therefore provide no evidence of a general spectral-accuracy advantage for SCBA-NEGF. Rather, SCBA-NEGF provides a self-consistent nonequilibrium description of subband populations, gain spectra, current densities, and bias rollovers without phenomenological dephasing parameters~\cite{wacker2013nonequilibrium,lindskog2014comparative}. By contrast, static radiative screening cannot determine which optically allowed transitions sustain population inversion and exhibits abrupt transition-selector jumps as the static basis grows (Fig.~S2e).

Bias sweeps clarify both spectral tunability and the ambiguity of nominal-field assignments (Figs.~\ref{fig:validation}d and~\ref{fig:validation}e). For Beck at 300~K, the NEGF gain peaks broadly near $47$--$48~\kVcm$ ($110.0~\cmInv$, $9.05\,\um$) and crosses the $9.10\,\um$ reference near peak gain, while the static selector jumps discontinuously between $47$ and $48~\kVcm$. For Kumar at 80~K, the NEGF peak sweeps smoothly from $3.11$~THz at $12.8~\kVcm$ through $3.90$~THz near $13.7~\kVcm$; the small nonmonotonic jitter in peak gain near $13.5$--$14.0~\kVcm$ arises from energy-grid discretization at $\Delta E \approx 0.8$~meV (Supplementary Sec.~S2), and refining the energy mesh to $0.2$~meV with parabolic peak interpolation shifts the nominal peak to $3.19$~THz and the crossing to $13.6$--$13.7~\kVcm$ (Table~S2). Because the exact internal fields of the measured devices are unknown, sweep crossings do not supersede the fixed-bias deviations in Table~\ref{tab:validation}.

To test transport magnitude directly against experiment, we compare isothermal Beck calculations with the pulsed threshold current density of $3.10~\kAcm$ measured at 292~K by Beck \emph{et~al.}~\cite{beck2002continuous} (excluding their $4.30~\kAcm$ CW value, which includes self-heating). Using the prescribed material threshold $g_{\mathrm{th}} = 15.79~\cmInv$, interpolation across the rising gain crossing gives $F_{\mathrm{th}} = 35.35~\kVcm$ and $J_{\mathrm{th}} = 4.81~\kAcm$, which is 55\% above experiment. The calculated threshold also increases more steeply with temperature ($T_0 = 119.5$~K) than the published pulsed fit ($T_0 = 171$~K; Fig.~\ref{fig:validation}f and Table~S1). Because assumed cavity losses, scattering parameters, and 1D idealizations can contribute to this offset---consistent with multi-sample NEGF--experiment comparisons in the literature~\cite{winge2016simulating}---we use SCBA-NEGF as a self-consistent transport model for comparative evaluation rather than claiming absolute experimental calibration.

\section{Bias-Induced Reversal of Gain Rankings}
\label{sec:reversal}

\begin{figure*}[t]
  \centering
  \includegraphics[width=\textwidth]{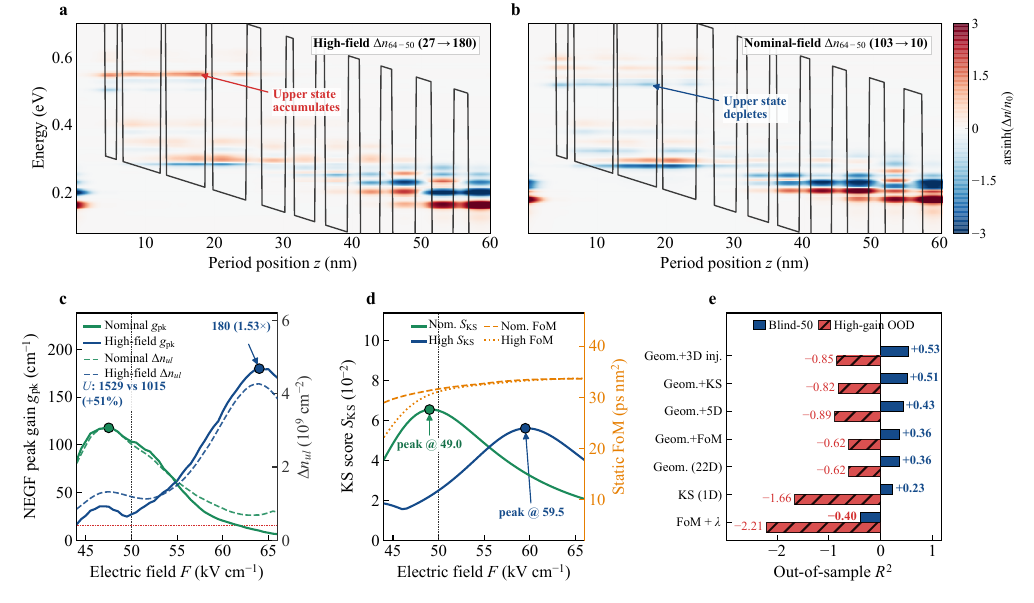}
  \caption{\textbf{Microscopic mechanism of operating-window migration and out-of-distribution (OOD) surrogate failure in Beck 22D.} \textbf{(a,~b)}~Carrier-density difference maps $\mathrm{arsinh}(\Delta n_{64-50} / n_0)$ ($n_0 = 1.5 \times 10^{17}~\mathrm{cm}^{-3}\,\mathrm{eV}^{-1}$) overlaid with the $64~\kVcm$ conduction band, marking active-region accumulation in the high-field design and depletion in the nominal-field design. \textbf{(c)}~Dense 45-point NEGF peak gain $g_{\mathrm{pk}}(F)$ (solid; peak ratio $179.7 / 117.8~\cmInv = 1.53\times$ at $64.0$ vs.\ $47.5~\kVcm$) and inferred population inversion $\Delta n_{ul}(F)$ (dashed); the inset utilities $U$ integrate in-band gain $g_{\mathrm{in}}(F)$ via Eq.~\eqref{eq:utility}. \textbf{(d)}~Hamiltonian injection descriptor $S_{\mathrm{KS}}(F)$ versus static FoM across electric field. \textbf{(e)}~Out-of-sample $R^2$ across seven static Gaussian-process feature sets on a 50-design blind test set and a 25-design high-gain OOD set.}
  \label{fig:migration}
\end{figure*}

Static radiative optimization behaves reliably only when structural changes remain tightly restricted. Across five 40-step optimization trials on the 22-layer Beck structure at fixed $F_0 = 50~\kVcm$ ($\pm 0.30$~nm per layer), restricting changes to the six most sensitive layers yields closely clustered NEGF gains ($110.8 \pm 1.5~\cmInv$, mean $\pm$ sample standard deviation, SD). Opening all 22 layers to trust-region Bayesian optimization (TuRBO~\cite{eriksson2019scalable}) drives the static FoM above $31~\mathrm{ps\,nm}^2$ in nearly every trial, yet widens the resulting NEGF gain spread 20-fold ($77.4 \pm 30.5~\cmInv$).

Two epitaxial designs from this 22D search illustrate the limitations of static radiative screening. Their FoM values differ by only 1.7\% ($31.11$ vs.\ $31.64~\mathrm{ps\,nm}^2$), and their predicted static wavelengths differ by $0.04\,\um$ ($9.16$ vs.\ $9.12\,\um$). Yet at the nominal field of $50~\kVcm$, their calculated SCBA-NEGF peak gains differ by nearly a factor of four, reaching $27.3$ and $103.3~\cmInv$, respectively. Increasing the electric field to $64~\kVcm$ completely reverses this ranking: the gain of the initially weaker high-field design rises to $179.7~\cmInv$, whereas that of the nominal-field design falls from its $47.5~\kVcm$ peak ($117.8~\cmInv$) to $10.2~\cmInv$ (Fig.~\ref{fig:migration}c).

The microscopic origin of this reversal becomes clear in the energy-resolved carrier-density differences $\Delta n_{64-50}(z, E) = n_{64}(z, E) - n_{50}(z, E)$ (Figs.~\ref{fig:migration}a and~\ref{fig:migration}b). Raising the field from $50$ to $64~\kVcm$ drives strong net electron accumulation near the upper laser state in the high-field design (peaking at $+3.60 \times 10^{17}~\mathrm{cm}^{-3}\,\mathrm{eV}^{-1}$ at $z = 17.4$~nm, $E = 0.552$~eV) and strong depletion in the nominal-field design ($-2.15 \times 10^{17}~\mathrm{cm}^{-3}\,\mathrm{eV}^{-1}$ at $z = 17.5$~nm, $E = 0.520$~eV). The inferred subband population inversion $\Delta n_{ul} = n_u - n_l$ reverses in parallel, rising from $1.19$ to $4.27 \times 10^9~\mathrm{cm}^{-2}$ in the high-field design while falling from $2.62$ to $0.69 \times 10^9~\mathrm{cm}^{-2}$ in the nominal-field design (Fig.~\ref{fig:migration}c, dashed curves), alongside accompanying changes in dipole overlap, broadening, and multi-channel coupling.

When evaluated across the full $[44, 66]~\kVcm$ bias range, the design ranked lower at the nominal field delivers 50.6\% greater integrated above-threshold gain ($U = 1528.8$ vs.\ $1015.0~\Uunit$; at $50~\kVcm$ its unrestricted peak lies at $10.15\,\um$, slightly outside the passband, so the in-band gain entering Eq.~\eqref{eq:utility} is $24.64~\cmInv$). This reversal persists under $\pm 30\%$ variations in interface-roughness (IFR) amplitude ($U_{\mathrm{high}}/U_{\mathrm{nom}} = 1.527$--$1.533$) and under independent $2\times$ refinements of the spatial and energy grids ($\le 1.5\%$ change; Figs.~S2c,~S2d and Table~S3). A nominal-field comparison can therefore misidentify a shift in the operating window as a loss of device performance.

Fast Hamiltonian descriptors computed without transport simulations capture only part of this behavior. Unlike the nearly monotonic static FoM, the injection descriptor $S_{\mathrm{KS}}(F)$ tracks the direction of resonance migration, peaking at $49.0~\kVcm$ for the nominal-field design and $59.5~\kVcm$ for the high-field design (Fig.~\ref{fig:migration}d). However, it still underestimates the SCBA-NEGF high-field peak ($64.0~\kVcm$) by $4.5~\kVcm$ because static Hamiltonians omit Hartree space-charge shifts, coherent tunneling hybridization, and collisional broadening across competing transitions. Evaluating seven Gaussian-process feature sets on a symmetry-verified 185-design Beck dataset reveals an even sharper limitation (Fig.~\ref{fig:migration}e). On 50 independent random blind-test designs, radiative features alone fail ($R^2 = -0.402$) and add nothing to 22D layer geometry ($R^2 = 0.363$), whereas adding the three injection descriptors $[O_{\mathrm{inj}}, S_{\mathrm{KS}}, \Delta E_{\mathrm{inj}}]$ lifts accuracy to $R^2 = 0.526$ ($\rho = 0.66$); appending the two radiative features in the five-descriptor composite (``Geom.+5D'') gives $R^2 = 0.43$, reflecting mild fixed-field noise even though $(Q_{\mathrm{eff}}, \delta_\lambda)$ remain useful for passband alignment across varying fields. On 25 high-gain out-of-distribution (OOD) designs generated by optimization, however, all seven static models collapse to negative $R^2$ ($-2.21$ to $-0.62$). Static descriptors thus aid screening on random perturbations, but cannot extrapolate reliably into high-gain regions discovered by an optimizer.

\section{Reshaping the Gain--Field Response}
\label{sec:reshaping}

\begin{figure*}[t]
  \centering
  \includegraphics[width=\textwidth]{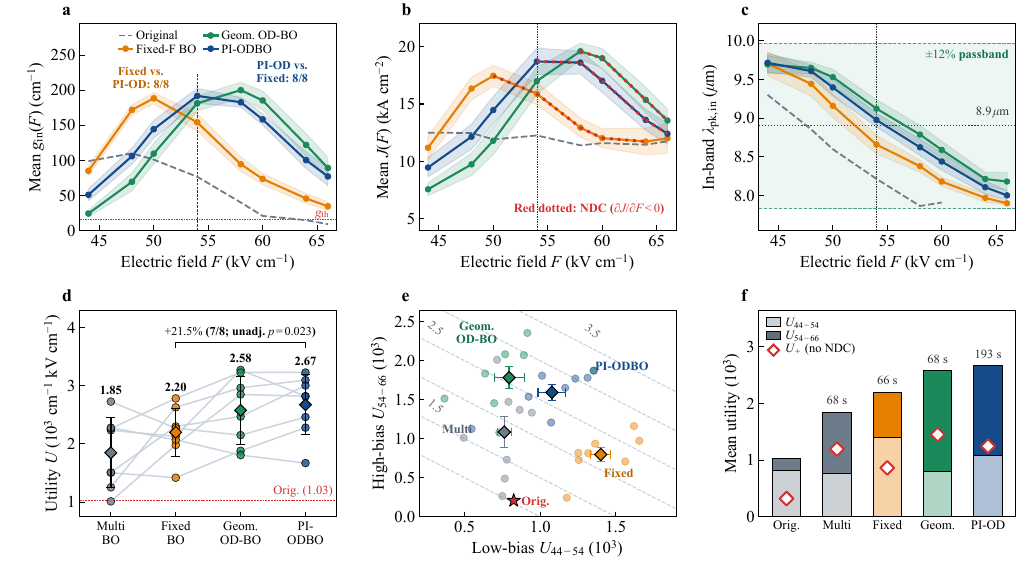}
  \caption{\textbf{Operating-domain reshaping and strategy comparison on Beck 22D across eight paired trials ($B = 24$ NEGF queries).} \textbf{(a)}~Mean $\pm$ standard error (SE) in-band gain $g_{\mathrm{in}}(F)$ showing the crossover between Fixed-Field BO and \piodbo{} (with paired win counts vs.\ each other across $44$--$50$ and $58$--$66~\kVcm$ annotated; Multi-Field BO is omitted from panels a--c for clarity and shown in panels d--f and Table~\ref{tab:beck}). \textbf{(b)}~Mean $\pm$ SE current density $J(F)$ with mean negative-differential-conductance ($\partial J/\partial F < 0$) segments in red dotted lines. \textbf{(c)}~In-band peak-gain wavelength $\lambda_{\mathrm{pk,in}}(F)$ (plotted over above-threshold fields $g_{\mathrm{in}} \ge g_{\mathrm{th}}$ for all curves) within the $8.9\,\um \pm 12\%$ passband. \textbf{(d)}~Paired domain utilities $U$ across strategies (diamonds: mean $\pm$ SD; unadjusted Wilcoxon $p = 0.023$, Holm-adjusted $p = 0.070$). \textbf{(e)}~Low-bias ($U_{44-54}$) versus high-bias ($U_{54-66}$) utility phase plane with iso-utility contours. \textbf{(f)}~Stacked utility decomposition (neutral legend swatches denote lower-bias and upper-bias portions) with positive-slope screened utility $U_+$ (red-edged diamonds) and mean search runtimes.}
  \label{fig:reshaping}
\end{figure*}

\begin{table*}[t]
\caption{Equal-budget ($B = 24$ NEGF queries) eight-trial Beck 22D benchmark ($m = 14$ reference; all 32 optimized designs cross-checked at $m = 16$ at their peak fields: Spearman $\rho_{14,16} = 0.9846$, median shift $1.81\%$, maximum current residual $4.43 \times 10^{-4}$; Figs.~S2a,~S2b). $U_+$ retains only positive-slope current segments ($\Delta J/\Delta F > 0$). Displayed sub-integrals $U_{44-54}$ and $U_{54-66}$ may differ from Total~$U$ by $0.1~\Uunit$ due to independent rounding.}
\label{tab:beck}
\footnotesize
\begin{ruledtabular}
\begin{tabular}{lrrrrrrr}
Strategy (Beck 22D, $B=24$) & Total $U$ & $g_{\mathrm{in}}(50)$ & Peak $g_{\mathrm{pk}}$ & $U_{44-54}$ & $U_{54-66}$ & $U_+$ & Runtime \\
 & ($\Uunit$) & ($\cmInv$) & ($\cmInv$) & ($\Uunit$) & ($\Uunit$) & ($\Uunit$) & (s) \\
\hline
Original Beck (reference) & 1031.9 & 100.9 & 109.9 & 826.5 & 205.4 & 314.8 & --- \\
Multi-Field BO & $1848.7 \pm 604.5$ & 97.3 & 155.4 & 762.8 & 1085.9 & 1195.1 & 68.3 \\
Fixed-Field BO ($F_0 = 50$) & $2198.7 \pm 416.9$ & \textbf{188.4} & 189.2 & \textbf{1400.7} & 797.9 & 862.7 & \textbf{65.7} \\
Geometric OD-BO ($w_\phi \equiv 0$) & $2578.3 \pm 585.1$ & 109.4 & \textbf{204.1} & 794.6 & \textbf{1783.6} & \textbf{1450.7} & 67.9 \\
\textbf{\piodbo{}} & $\mathbf{2672.4 \pm 512.8}$ & 144.3 & 194.8 & 1077.6 & 1594.8 & 1245.9 & 192.7 \\
\end{tabular}
\end{ruledtabular}
\end{table*}

To test whether active operating-domain optimization overcomes fixed-bias limitations, we compared \piodbo{} against three equal-budget baselines ($B = 24$ SCBA-NEGF queries) across all 22 layers of the Beck structure over eight paired random seeds (Fig.~\ref{fig:reshaping} and Table~\ref{tab:beck}). Multi-Field BO evaluates a fixed four-field stencil per structure, Fixed-Field BO optimizes $g_{\mathrm{in}}(\bm{t}, 50~\kVcm)$, and Geometric OD-BO uses the exact same joint Gaussian process, active field selection, candidate bank, and initial queries as \piodbo{} with $w_\phi \equiv 0$.

Optimizing the operating-domain utility substantially alters the shape of the gain--field characteristic (Fig.~\ref{fig:reshaping}a). At the nominal bias of $50~\kVcm$, the structures found by \piodbo{} deliver 23.4\% less gain on average than those from Fixed-Field BO ($144.3$ vs.\ $188.4~\cmInv$), losing in all eight paired trials across $44$--$50~\kVcm$. Between $50$ and $54~\kVcm$, however, \piodbo{} overtakes Fixed-Field BO (winning $7/8$ trials at $54~\kVcm$) and wins all eight paired trials at every field from $58$ to $66~\kVcm$. This redistribution raises the integrated above-threshold gain by 21.5\% ($\Delta U = +473.8~\Uunit$, $7/8$ paired trials; Fig.~\ref{fig:reshaping}d), even though the mean peak gain and above-threshold field range increase by only 2.9\% ($194.8$ vs.\ $189.2~\cmInv$) and 2.4\% ($22.0$ vs.\ $21.5~\kVcm$), respectively. In the factored view of Eq.~\eqref{eq:utility}, the improvement stems primarily from raising the mean excess gain inside the operating window rather than extending its endpoints.

Projecting all 32 optimized designs onto the $(U_{44-54}, U_{54-66})$ phase plane highlights how each strategy reallocates gain (Fig.~\ref{fig:reshaping}e). Fixed-Field BO concentrates in the low-bias corner, Geometric OD-BO shifts aggressively toward high bias at the expense of low-field gain, and \piodbo{} advances toward the upper-right iso-utility frontier ($+99.9\%$ high-field utility above $54~\kVcm$; sensitivity checks confirm positive high-field gains for any split between $48$ and $60~\kVcm$). Concurrently, the in-band peak wavelength $\lambda_{\mathrm{pk,in}}(F)$ (evaluated strictly inside the $8.9\,\um \pm 12\%$ passband; Fig.~\ref{fig:reshaping}c) is red-shifted at low bias ($9.40$--$9.53\,\um$ at $50~\kVcm$ vs.\ $9.16\,\um$ for Fixed-Field BO) so that high-field Stark tuning brings emission near the $8.9\,\um$ band center at peak gain.

Operating at higher bias also introduces electrical trade-offs. All three plotted optimized families enter mean negative differential conductance (NDC, $\partial J/\partial F < 0$) beyond their respective alignment peaks (Fig.~\ref{fig:reshaping}b), which can promote electric-field domain formation~\cite{wacker2002semiconductor}. Even under a conservative per-design screen $U_+$ that discards all bias intervals with $\Delta J/\Delta F \le 0$ (Fig.~\ref{fig:reshaping}f), both \piodbo{} ($+44.4\%$) and Geometric OD-BO ($+68.2\%$) retain substantial advantages over Fixed-Field BO without explicit NDC constraints in the objective.

The eight paired trials provide stronger evidence for the operating-domain formulation than for the additional contribution of the physics-informed kernel. Relative to Fixed-Field BO, \piodbo{} yields an unadjusted two-sided Wilcoxon $p = 0.0234$ (95\% paired bootstrap confidence interval, CI, $[+181.2, +707.9]$), and relative to Multi-Field BO it wins $6/8$ trials ($\Delta U = +823.7$, $p = 0.0547$); under family-wise Holm correction across all three pairwise comparisons, the minimum adjusted $p$-value is $0.0703$, reflecting the modest sample size. Directly comparing \piodbo{} against Geometric OD-BO---which share identical initial observations and candidate banks---shows only a $+3.6\%$ mean increment ($p = 0.578$, 4 wins, 1 tie, 3 losses) at $2.84\times$ longer runtime ($192.7$ vs.\ $67.9$~s) due to repeated Hamiltonian retilting. Although the physics descriptors preserve somewhat higher low-field gain ($1077.6$ vs.\ $794.6$), the primary improvement comes from the operating-domain objective and active joint-GP field selection.

\section{Electrothermal Trade-Offs in Mid-Infrared Lasers}
\label{sec:bai}

\begin{figure*}[t]
  \centering
  \includegraphics[width=\textwidth]{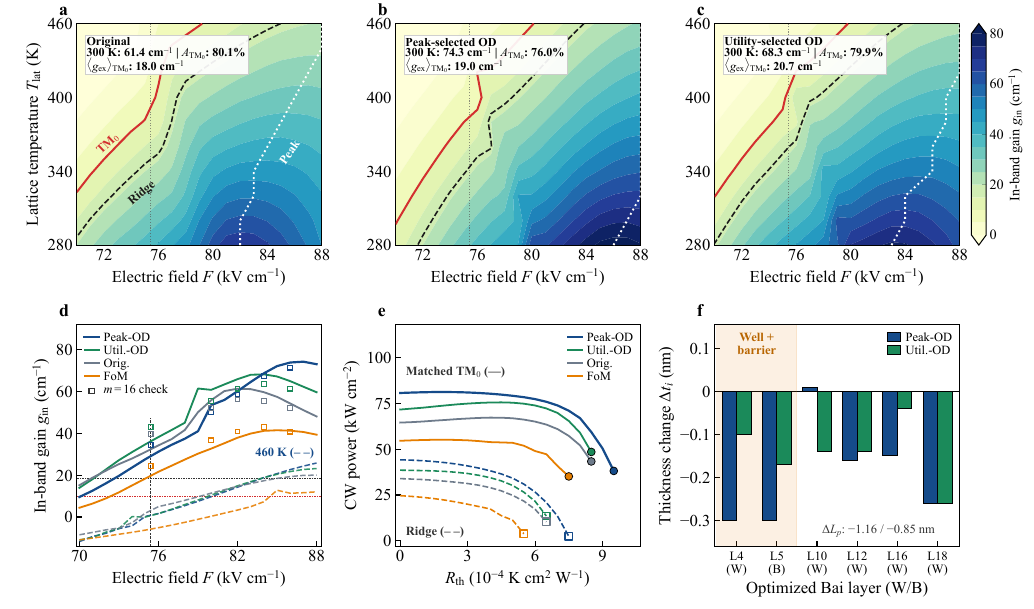}
  \caption{\textbf{Electrothermal trade-offs and epitaxial layer control in the strain-balanced Bai $4.6\,\um$ QCL (unified $19 \times 10$ grid).} \textbf{(a--c)}~2D in-band gain maps $g_{\mathrm{in}}(F, T)$ for Original, Peak-selected OD, and Utility-selected OD structures with matched-$\mathrm{TM}_0$ (red solid) and ridge (black dashed) thresholds, nominal bias, peak-gain ridges (white dotted), and full-grid mean excess gain $\langle g_{\mathrm{ex}}\rangle_{\mathrm{TM}_0}$. \textbf{(d)}~300~K ($m = 14$ solid, $m = 16$ open squares) and 460~K (dashed) gain slices. \textbf{(e)}~Modeled CW output power versus thermal resistance $R_{\mathrm{th}}$ for matched-$\mathrm{TM}_0$ (solid) and ridge (dashed) cavities. \textbf{(f)}~Layer thickness changes relative to the original structure (total period-length changes $\Delta L_p = -1.16$ and $-0.85$~nm), highlighting the active well--barrier pair L4--L5 restored in Figs.~S2g and~S2h.}
  \label{fig:bai}
\end{figure*}

\begin{table*}[t]
\caption{Unified 760-point ($19 \times 10$) electrothermal comparison on Bai $4.6\,\um$ ($g_{\mathrm{th}}^{\mathrm{TM}_0} = 10.03~\cmInv$, $g_{\mathrm{th}}^{\mathrm{ridge}} = 18.46~\cmInv$). Here $\langle g_{\mathrm{ex}}\rangle_{\mathrm{TM}_0}$ denotes the mean of $[g_{\mathrm{in}}(F, T) - g_{\mathrm{th}}^{\mathrm{TM}_0}]_+$ averaged over the entire 2D $(F, T)$ domain (distinct from the above-threshold-only mean $\bar{g}_{\mathrm{ex}}$ in Eq.~\eqref{eq:utility}). $R_{\mathrm{th,max}}$ is evaluated on a discrete $0.5 \times 10^{-4}~\RthUnit$ grid at $T_{\mathrm{sink}} = 300$~K within $F \le 88~\kVcm$, $T_{\mathrm{act}} \le 460$~K.}
\label{tab:bai}
\footnotesize
\begin{ruledtabular}
\begin{tabular}{lrrrrrrr}
Candidate (Bai $4.6\,\um$, $19 \times 10$) & 300~K Peak $g_{\mathrm{in}}$ & 380~K & 460~K & $A_{\mathrm{TM}_0}$ & $A_{\mathrm{ridge}}$ & $\langle g_{\mathrm{ex}}\rangle_{\mathrm{TM}_0}$ & CW $R_{\mathrm{th,max}}$ ($\mathrm{TM}_0$ / Ridge) \\
 & ($\cmInv$ @ $\kVcm$) & ($\cmInv$) & ($\cmInv$) & (\%) & (\%) & ($\cmInv$) & ($10^{-4}~\RthUnit$) \\
\hline
Original & 61.42 @ 82 & 36.88 & 20.03 & \textbf{80.08} & 65.31 & 18.03 & 8.5 / 6.5 \\
FoM-optimized (22D) & 41.53 @ 85 & 26.86 & 12.81 & 57.02 & 36.30 & 7.96 & 7.5 / 5.5 \\
Peak-selected OD (6-layer) & \textbf{74.34 @ 87} & \textbf{46.68} & \textbf{25.84} & 76.05 & 60.61 & 19.04 & \textbf{9.5 ($+11.8\%$) / 7.5 ($+15.4\%$)} \\
Utility-selected OD (6-layer) & 68.29 @ 84 & 41.70 & 23.21 & 79.86 & \textbf{66.45} & \textbf{20.71 ($+14.9\%$)} & 8.5 / 6.5 \\
\end{tabular}
\end{ruledtabular}
\end{table*}

The structure that tolerates the largest thermal resistance does not provide the widest operating range in the field--temperature plane. To quantify this electrothermal trade-off, we mapped four 22-layer strain-balanced $4.6\,\um$ structures (Bai family~\cite{bai2008room,bai2010quantum}) across a unified $19 \times 10$ grid spanning $F \in [70, 88]~\kVcm$ and $T_{\mathrm{lat}} \in [280, 460]$~K (Fig.~\ref{fig:bai} and Table~\ref{tab:bai}). The four designs include the Original stack, a 22D FoM-optimized structure, and two candidates from a six-layer geometric operating-domain optimization (Appendix~\ref{app:odbo}) selected for maximum 300~K peak gain (Peak-selected OD) or maximum 300~K domain utility (Utility-selected OD).

Comparing the 2D gain maps and modeled CW output curves reveals three distinct regimes (Figs.~\ref{fig:bai}a--\ref{fig:bai}e). Static FoM optimization degrades both metrics, shrinking matched-$\mathrm{TM}_0$ above-threshold coverage from $80.1\%$ to $57.0\%$ and lowering the CW thermal-resistance cutoff. Peak-selected OD lifts peak gain to $74.3~\cmInv$ at $87~\kVcm$ (300~K) and retains $25.8~\cmInv$ at 460~K, raising its maximum tolerable thermal resistance by $+11.8\%$ (matched $\mathrm{TM}_0$) and $+15.4\%$ (ridge), yet contracts 2D coverage to $76.0\%$ ($\mathrm{TM}_0$) and $60.6\%$ (ridge). Utility-selected OD instead accepts a lower 300~K peak ($68.3~\cmInv$ at $84~\kVcm$) while preserving matched-$\mathrm{TM}_0$ coverage ($79.9\%$), achieving the widest ridge coverage ($66.5\%$), and raising the 2D full-grid mean excess gain $\langle g_{\mathrm{ex}}\rangle_{\mathrm{TM}_0}$ by $+14.9\%$ (from $18.03$ to $20.71~\cmInv$; restricted to the above-threshold area alone, Peak-selected and Utility-selected OD average $25.04$ and $25.93~\cmInv$, respectively). Basis-size checks at $m = 16$ (open squares in Fig.~\ref{fig:bai}d) exhibit larger relative shifts on the rising low-field flank ($+18.8\%$ to $+23.4\%$ at $75.4~\kVcm$) and modest shifts near peak gain ($-2\%$ to $-8\%$ across $82$--$86~\kVcm$), while preserving the relative ranking of all four designs.

Paired layer-restoration controls link this bias selectivity to a specific active-region motif. Both operating-domain designs thin the fourth layer ($4.30$~nm well, L4) and fifth layer ($1.30$~nm barrier, L5; Fig.~\ref{fig:bai}f). Restoring only L4 and L5 to their original thicknesses isolates their net effect (Figs.~S2g and~S2h). In the Peak-selected background, thinning both layers by $0.30$~nm shifts the 300~K gain peak from $84$ to $87~\kVcm$ and increases peak gain from $61.61$ to $74.34~\cmInv$, yet low-field loss limits the integrated excess-gain increase to $3.1\%$. In the Utility-selected background, gentler thinning ($-0.10$~nm well, $-0.17$~nm barrier) shifts the peak by only $1~\kVcm$ (from $83$ to $84~\kVcm$) while raising integrated excess gain by $11.4\%$.

These results indicate that the preferred epitaxial design depends on the intended thermal and drive constraints. Designs with concentrated high-field gain can benefit CW operation when heat extraction is limiting~\cite{pierscinska2021indepth}, whereas a broader gain distribution is preferable when drive field and active-region temperature vary substantially. All CW estimates remain bounded by the sampled ($F \le 88~\kVcm$, $T_{\mathrm{act}} \le 460$~K) domain and our fixed-loss Rigrod model without carrier clamping or series resistance (Appendix~\ref{app:cw}).

\section{Thermal and Spectral Constraints in Terahertz Lasers}
\label{sec:thz}

\begin{figure*}[t]
  \centering
  \includegraphics[width=\textwidth]{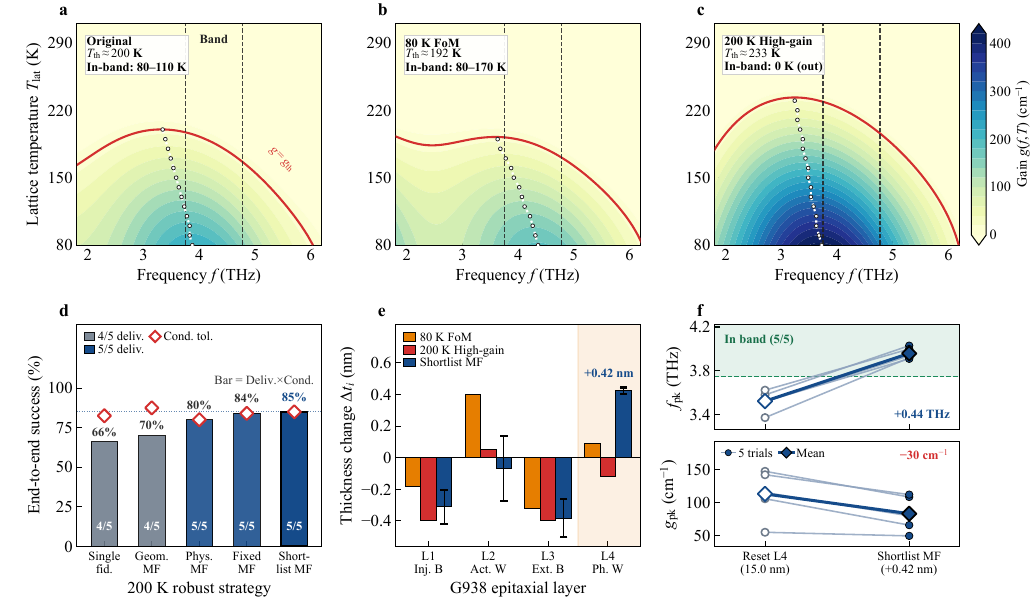}
  \caption{\textbf{Thermal--spectral conflict, simulated fabrication success, and phonon-well frequency locking in the G938 THz QCL.} \textbf{(a--c)}~2D spectral--thermal gain maps $g(f, T)$ ($m = 6$, $\Delta E = 0.2$~meV, $T_e = T_{\mathrm{lat}} + 30$~K, without Poisson feedback) comparing Original, 80~K FoM, and 200~K High-gain structures against the frequency-dependent double-metal threshold $g_{\mathrm{th}}(f)$ (red contour) and target passband. \textbf{(d)}~Simulated end-to-end MBE success rate across five 200~K multi-fidelity strategies (460 draws at $\sigma_t = 0.10$~nm): bars show unconditional end-to-end success (gray: $4/5$ delivered; blue: $5/5$ delivered), red-edged diamonds show conditional tolerance (``Cond.\ tol.'') among delivered designs. \textbf{(e)}~4-layer thickness changes relative to the reference (active well L2, ``Act.\ W''; doped phonon/injector well L4, ``Ph.\ W'', shaded; error bars show sample SD). \textbf{(f)}~Paired L4 restoration control resetting L4 to $15.00$~nm (open) versus Shortlist MF L4 (filled; thin lines: 5 trials; diamonds: means).}
  \label{fig:thz}
\end{figure*}

\begin{table*}[t]
\caption{G938 multi-fidelity benchmarks across two cost protocols ($12\times$ 10-trial nominal unconditional verified peak gain $U_{\mathrm{all}}$ and $3.5\times$ 5-trial robust fabrication-tolerance evaluation; full strategy definitions in Appendix~\ref{app:mfbo}). All strategies enforce the identical $[3.749, 4.771]$~THz passband and $15.5~\cmInv$ threshold.}
\label{tab:g938}
\footnotesize
\begin{ruledtabular}
\begin{tabular}{lrrrrr}
Strategy (G938, $m=6$, $\Delta E = 0.2$~meV) & $12\times$ Deliv. & $12\times$ $U_{\mathrm{all}}$ & $3.5\times$ Deliv. & $3.5\times$ Cond.\ Tol. & $3.5\times$ End-to-End \\
 & (10 trials) & ($\cmInv$) & (5 trials) & (\%) & Success (\%) \\
\hline
Single-fidelity BO & 9/10 & 55.58 & 4/5 & 82.5 & 66.0 \\
Geometric multi-fidelity BO & 7/10 & 79.64 & 4/5 & 87.5 & 70.0 \\
Fixed multi-fidelity BO & 10/10 & 81.97 & 5/5 & 84.0 & 84.0 \\
Physics-informed multi-fidelity BO & 10/10 & 88.37 & 5/5 & 80.0 & 80.0 \\
Low-fidelity-only BO & 8/10 & 90.18 & --- & --- & --- \\
\textbf{Shortlisted multi-fidelity BO} & \textbf{10/10} & \textbf{95.01} & \textbf{5/5} & 85.0 & \textbf{85.0} \\
\end{tabular}
\end{ruledtabular}
\end{table*}

How should the operating temperature of a frequency-selective THz laser be defined? A gain-threshold criterion alone can give a misleading answer when the dominant optical transition redshifts with temperature. To illustrate this conflict, we mapped the 4-layer GaAs/AlGaAs THz structure (G938~\cite{khalatpour2023enhanced}) across $T_{\mathrm{lat}} \in [80, 310]$~K under a continuous non-Poisson sweep with $T_e = T_{\mathrm{lat}} + 30$~K (Figs.~\ref{fig:thz}a--\ref{fig:thz}c); this continuous electronic-temperature schedule maintains a uniform $+30$~K hot-electron offset across the full scan rather than tapering to $T_e = T_{\mathrm{lat}}$ by $200$~K. The Original stack crosses the frequency-dependent Drude Au/Au double-metal waveguide threshold $g_{\mathrm{th}}(f)$ (evaluated with temperature-independent metal optical constants) near $T_{\mathrm{th}} \approx 200$~K, yet its peak exits the $[3.75, 4.77]$~THz passband above 110~K. Optimizing gain at 200~K raises $T_{\mathrm{th}}$ to ${\approx}233$~K ($426~\cmInv$ at 80~K), but leaves the dominant gain peak outside the passband at every sampled temperature. By contrast, the design optimized for its 80~K radiative FoM starts blue-shifted at $4.36$~THz and maintains spectral compliance up to 170~K despite a lower threshold crossing ($T_{\mathrm{th}} \approx 192$~K).

Because G938 has only four epitaxial layers and is optimized here at a fixed design bias ($24.3~\kVcm$) and elevated temperature ($T_e = T_{\mathrm{lat}} = 200$~K with self-consistent Hartree--Poisson feedback), the primary bottleneck shifts from bias-domain exploration to resolving fine energy meshes ($\Delta E = 0.2$~meV) under strict passband and growth-tolerance constraints. We therefore evaluated multi-fidelity Bayesian optimization strategies that combine coarse low-fidelity ($m = 3$, $\Delta E = 0.8$~meV) and high-fidelity ($m = 6$, $\Delta E = 0.4$~meV) transport queries under identical passband ($[3.749, 4.771]$~THz) and threshold ($15.5~\cmInv$) constraints, with full strategy definitions given in Appendix~\ref{app:mfbo}. Using 20 Gaussian MBE thickness perturbations ($\sigma_t = 0.10$~nm) per delivered design (460 total calculations at $m = 6$, $\Delta E = 0.2$~meV; Fig.~\ref{fig:thz}d and Table~\ref{tab:g938}), we separate optimization delivery rate (fraction of trials yielding a nominally feasible in-band design), conditional fabrication tolerance among delivered designs, and their product---simulated end-to-end success rate.

Conditional tolerance is high across all five strategies ($80.0\%$--$87.5\%$); across the four shared trials where both single-fidelity BO and shortlisted multi-fidelity BO succeeded, conditional tolerance rises only modestly from $82.50\%$ ($66/80$) to $86.25\%$ ($69/80$). Thus, of the $+19$ extra passing draws lifting simulated end-to-end success from $66.0\%$ to $85.0\%$ (paired Wilcoxon $p = 0.438$; replay and original pipeline calculations both use parabolic sub-grid peak interpolation and differ by one boundary draw lying within $< 0.001$~THz of $3.749$~THz, giving $85.0\%$ vs.\ $86.0\%$), 16 come directly from eliminating one single-fidelity failure to identify a feasible design. A separate 10-trial benchmark at a $12\times$ cost ratio corroborates this reliability gain, where shortlisted multi-fidelity search delivers $10/10$ feasible designs and raises unconditional verified peak gain $U_{\mathrm{all}}$ from $55.6$ to $95.0~\cmInv$ ($p = 0.049$ unadjusted, $p = 0.244$ Holm-adjusted across five comparisons).

All five shortlisted designs widen the fourth layer---the $15.00$~nm doped phonon/injector well (L4), which confines the lower laser and injector states while the $7.50$~nm second layer (L2) hosts the upper laser state---by $+0.422 \pm 0.022$~nm, whereas the unconstrained 200~K high-gain design thins L4 (Fig.~\ref{fig:thz}e). Restoring L4 alone to $15.00$~nm in each design and recomputing 200~K transport drives all five structures below the $3.749$~THz passband edge (mean $3.520$~THz) while increasing mean peak gain to $112.9~\cmInv$ (Table~S4). Re-applying the optimized L4 width lowers the lower-laser-state energy $E_l$ relative to the upper state localized in L2, shifting every design upward into the passband ($5/5$ compliant, mean $3.958$~THz, $+0.44$~THz) while detuning resonant LO-phonon depopulation and reducing peak gain in every pair to $83.1~\cmInv$ ($-30~\cmInv$; Fig.~\ref{fig:thz}f). Local finite differences likewise confirm L4 as the dominant frequency lever (Fig.~S2i). This paired control isolates the nominal gain--frequency trade-off governed by the doped phonon/injector well L4 without attributing the end-to-end success gain in Fig.~\ref{fig:thz}d solely to growth tolerance.

\section{Discussion and Conclusions}
\label{sec:discussion}

Taken together, our results point to a structural coupling that conventional QCL inverse design overlooks. Standard fixed-bias optimization treats the operating electric field as an external parameter, seeking $\bm{t}^* = \arg\max_{\bm{t}} g(\bm{t}, F_0)$. In resonant-tunneling heterostructures, however, the resonant alignment condition itself depends on the layer thicknesses, $F_{\mathrm{res}} = F_{\mathrm{res}}(\bm{t})$. Modifying the epitaxial stack therefore alters the conditions under which the device operates effectively. Across the three devices examined here, single-point criteria miss distinct aspects of this dependence. Peak gain at nominal bias misses field-dependent gain redistribution in Beck $9.1\,\um$, room-temperature peak gain misses the competition between CW thermal tolerance and 2D coverage in Bai $4.6\,\um$, and gain-limited operating temperature misses spectral drift out of the target band in G938 ${\approx}4.0$~THz.

Our surrogate benchmarks also highlight a broader lesson for scientific machine learning in device design. Adding Hamiltonian injection descriptors substantially improves offline prediction on randomly sampled structures ($R^2$ rising from $0.363$ to $0.526$ on the 50-design blind test set), yet all static models fail on optimization-generated high-gain designs, and embedding the composite kernel in online \piodbo{} adds only $3.6\%$ mean utility over geometric OD-BO ($p = 0.578$) at $2.84\times$ the computational cost. Improved predictive accuracy on randomly sampled structures does not necessarily translate into improved optimization efficiency. During inverse design, the search progressively concentrates on structures that differ from the distribution used to assess surrogate accuracy. The value of a physical descriptor must therefore be judged under the evolving distribution of the optimization process itself; future work should test resonance-aligned coordinates $F - F_{\mathrm{KS}}(\bm{t})$ and vectorized band retilting to extract greater benefit without runtime overhead.

Several physical and statistical boundaries govern the interpretation of these findings. Fixed-bias spectral checks show larger mean deviations for SCBA-NEGF than for the static selector ($7.56\%$ vs.\ $2.20\%$), and isothermal 292~K Beck calculations overestimate the measured pulsed threshold current by $55\%$. Because numerical convergence does not establish experimental accuracy, all rankings, thermal cutoffs, and simulated fabrication success rates represent conditional model predictions awaiting paired epitaxial growth and characterization. Likewise, our effective-1D transport solver omits explicit $k_\parallel$ quadrature and real-part scattering level shifts, our CW analysis assumes unity internal quantum efficiency within a fixed-loss Rigrod model on a bounded $(F, T)$ grid, static NDC screening does not model full multi-period electric-field domain dynamics, and the 5--10 trial ensembles yield Holm-adjusted $p$-values ($0.0703$ on Beck; $0.244$ on G938) that motivate larger campaigns as solver throughput improves.

By releasing \qwsim{} as a modular open-source platform, this work provides a reproducible foundation on which researchers can test alternative scattering models, incorporate explicit electrical-stability or thermal--spectral constraints, and apply operating-domain optimization to new heterostructures. The operating conditions of a quantum cascade laser are themselves sensitive to its epitaxial design. Accounting for this dependence allows inverse design to address the range of conditions over which useful gain is maintained, including regimes that would be overlooked at a prescribed bias.

\begin{acknowledgments}
This work is supported by the Advanced Materials--National Science and Technology Major Project (No.\ 2025ZD0618401), the National Natural Science Foundation of China (Nos.\ 12504285 and 22603140), the Basic Research Program of Jiangsu (No.\ BK20250472), and the Fundamental Research Funds for the Central Universities. The numerical calculations were performed on the supercomputing system in the Supercomputing Center of the University of Science and Technology of China.
\end{acknowledgments}

\makeatletter
\let\orig@hangfrom@section\@hangfrom@section
\let\orig@sectioncntformat\@sectioncntformat
\makeatother
\appendix

\section{Band Structure, Periodic SCBA-NEGF Transport, and Numerical Safeguards}
\label{app:negf}

All simulations were executed using the open-source \qwsim{} framework (Python, Apache-2.0 license) with a single fixed material-parameter library and without per-design parameter fitting. Epitaxial conduction-band profiles incorporate temperature-dependent Varshni bandgaps, strain-balanced Pikus--Bir offsets where applicable (Bai $4.6\,\um$), and three-band $\bm{k}\cdot\bm{p}$ nonparabolicity~\cite{sirtori1994nonparabolicity} discretized at $\Delta z = 0.1$~nm on the reference transport mesh. Periodic RRS bases are constructed via three-period diagonalization with two-pass modified Gram--Schmidt orthogonality-aware deduplication for moderate-offset devices (Beck $m = 14$, G938 $m = 6$), and via tilted conduction-band-edge Wannier--Stark bracketing for deep strain-balanced wells ($\Delta E_c \ge 0.70$~eV, Bai $m = 14$).

Within each periodic RRS basis, stationary carrier transport is evaluated in an effective-1D single-$k_\parallel$ approximation (evaluating the in-plane momentum at a single representative $k_\parallel$ point per subband) by solving the coupled Dyson and Keldysh equations self-consistently in the self-consistent Born approximation~\cite{wacker2013nonequilibrium,lee2002nonequilibrium},
\begin{align}
  G^R(E) &= \left[ E I - H - \Sigma^R(E) \right]^{-1}, \label{eq:dyson} \\
  G^<(E) &= G^R(E)\,\Sigma^<(E)\,G^A(E), \label{eq:keldysh}
\end{align}
where $H$ includes nearest-neighbor interperiod couplings $H_{\pm 1}$ and the self-consistent electron Hartree potential energy $V_H(z)$ satisfying the 1D Poisson equation with period-averaged static permittivity $\bar{\varepsilon}$,
\begin{equation}
  \frac{\mathrm{d}^2 V_H(z)}{\mathrm{d}z^2} = -\frac{e^2}{\bar{\varepsilon}}\left[ n(z) - N_D(z) \right],
  \label{eq:poisson}
\end{equation}
coupled to diagonal RRS matrix-element updates in the outer Hartree--Poisson loop (convergence tolerance $1$~meV, mixing factor $0.35$, up to six outer loops). Scattering self-energies $\Sigma^{R,<}$ are formulated in the diagonal purely imaginary approximation ($\mathrm{Re}\,\Sigma^R_{\mathrm{scat}} \equiv 0$, capturing collisional broadening without scattering-induced energy shifts) across six mechanisms: 2D-continuum polar LO-phonon scattering, inelastic acoustic phonons, IFR~\cite{unuma2003intersubband}, ionized-impurity scattering with hybrid $\max(q_{\mathrm{2D}}, q_{\mathrm{3D}})$ Debye--Thomas--Fermi screening, alloy disorder, and static RPA-screened electron--electron scattering, coupled to Kubo linear-response optical gain spectra. System-level default material, IFR, and screening parameters are tabulated in Table~S5.

Basis reliability checks enforce an above-barrier mode fraction $N_{E > E_c}/m \le 15\%$, interperiod coupling Frobenius norm $\|H_{+1}\|_{\mathrm{F}} \le 30$~meV, and three-period ground-state asymmetry $\Delta E_0 \le 15$~meV (Fig.~S1). On Beck 22D, initial $\bm{k}\cdot\bm{p}$ basis construction takes $53.5$~ms, cached single-field retilting takes $28.0$~ms ($331$~ms for seven fields), and one $m = 14$ SCBA-NEGF solve takes $1737$~ms. Continuous temperature sweeps in Figs.~\ref{fig:thz}a--\ref{fig:thz}c omit self-consistent Poisson feedback; mathematical definitions of the static transition selector, current-conservation residual $\varepsilon_J$, mesh checks, and threshold-current extraction are documented in the Supplementary Information.

\section{Operating-Domain Bayesian Optimization and Statistical Protocols}
\label{app:odbo}

In the Beck 22D benchmark, all 22 layer thicknesses vary within $\pm 0.30$~nm (clamped at $\ge 0.50$~nm) over $\mathcal{F} = [44, 66]~\kVcm$ with passband $8.9\,\um \pm 12\%$ ($7.832$--$9.968\,\um$) and threshold $g_{\mathrm{th}} = 15.79~\cmInv$. All four strategies run across eight paired random seeds with a strict budget of $B = 24$ SCBA-NEGF queries ($m = 14$). Fixed-Field BO initializes six structures (baseline plus five uniform draws) at $F_0 = 50~\kVcm$ and performs 18 GP-UCB ($\beta = 1.5$) queries over 800 global plus 200 local (Gaussian step $\sigma = 0.15$ in normalized $[0, 1]^D$ box coordinates) candidates. Multi-Field BO evaluates every candidate on the fixed four-field stencil $\{46, 52, 58, 64\}~\kVcm$, using three initial structures (12 calls) followed by three GP-UCB ($\beta = 1.5$) structures (24 calls total).

Geometric OD-BO and \piodbo{} share an identical 80-candidate initial bank (baseline plus 79 uniform draws) and six initial $(\bm{t}, F)$ observations (three fields on the baseline plus three random bank members) over the seven-field acquisition grid $\{44, 48, 52, 56, 60, 64, 66\}~\kVcm$, adding four local Gaussian perturbations ($\sigma = 0.14$ in normalized $[0, 1]^D$ coordinates) around the structure with the highest observed single-point gain per iteration. For \piodbo{}, the static Hamiltonian descriptors $\bm{\phi}$ are computed at $m = 10$ modes per period and standardized with clipping to $[-5, 5]$. Composite-GP hyperparameters are selected by log marginal likelihood over $w_\phi \in \{0.0, 0.15, 0.30, 0.50, 0.75\}$ ($w_\phi \equiv 0$ for Geometric OD-BO), $\ell_x \in \{0.4, 0.9, 1.8\}$, $\ell_F \in \{0.18, 0.30\}$, $\ell_\phi \in \{0.8, 1.6, 3.0\}$, and standardized noise variance $\sigma_n^2 \in \{0.005, 0.03, 0.10\}$. Given posterior mean $\mu_j$ and standard deviation $\sigma_j$ at acquisition grid field $F_j$ with trapezoidal weight $w_j$ and standardized margin $z_j = (\mu_j - g_{\mathrm{th}})/\sigma_j$, candidate designs maximize $u_{\mathrm{mean}}(\bm{t}) + \beta\,u_{\mathrm{unc}}(\bm{t})$, where
\begin{align}
  u_{\mathrm{mean}}(\bm{t}) &= \sum_{j=1}^{M} w_j \left[ (\mu_j - g_{\mathrm{th}})\Phi(z_j) + \sigma_j\,\varphi(z_j) \right], \label{eq:umean} \\
  u_{\mathrm{unc}}(\bm{t}) &= \sum_{j=1}^{M} w_j\,\sigma_j \max\!\left(\Phi(z_j),\, 0.15\right), \label{eq:uunc}
\end{align}
with standard normal density $\varphi$, cumulative distribution $\Phi$, and exploration weight $\beta = 1.25$ ($\beta = 0.30$ during the final three queries). Active field selection evaluates Eq.~\eqref{eq:acq} using effective quadrature weights $w_{\mathrm{eff},j} = w_j \max(\Phi(z_j), 0.10)$ and scaled observation noise $\sigma_{\mathrm{obs}}^2 = s_y^2 \sigma_n^2$. After exhausting budget $B$, the recommended structure maximizes the conservative posterior utility $\bm{t}^\star = \arg\max_{\bm{t}} U(\bm{\mu}(\bm{t}) - 0.25\,\bm{\sigma}(\bm{t}))$ over all evaluated designs.

All 32 optimized Beck designs are verified on $\{44, 48, 50, 54, 58, 60, 64, 66\}~\kVcm$ at $m = 14$ and cross-checked at their $m = 14$ peak field with $m = 16$ ($\rho_{14,16} = 0.9846$, $r = 0.9930$, median shift $1.81\%$, maximum current residual $4.43 \times 10^{-4}$; Figs.~S2a and~S2b). Paired comparisons use exact two-sided Wilcoxon signed-rank tests~\cite{wilcoxon1945individual}, 10\,000-resample paired bootstrap 95\% CIs, and Holm--Bonferroni multiplicity correction~\cite{holm1979simple}.

In the Bai $4.6\,\um$ six-layer operating-domain study (Sec.~\ref{sec:bai}), the six highest-sensitivity layers (1-based indices L4, L5, L10, L12, L16, and L18, selected by local finite-difference gain sensitivity) vary within $\pm 0.30$~nm (rounded to $0.01$~nm) over $\mathcal{F} = [70, 88]~\kVcm$ with passband $4.6\,\um \pm 12\%$ ($4.048$--$5.152\,\um$) and threshold $g_{\mathrm{th}}^{\mathrm{TM}_0} = 10.03~\cmInv$. Each trial uses $B = 24$ SCBA-NEGF queries ($m = 14$, $300$~K) driven by the anisotropic Mat\'ern-5/2 geometric OD-BO surrogate (without physics kernel) and is verified on a nine-field 300~K grid; the Peak-selected OD and Utility-selected OD structures in Fig.~\ref{fig:bai} and Table~\ref{tab:bai} are independent finalists from this three-trial campaign subsequently mapped on the unified $19 \times 10$ $(F, T)$ grid alongside the Original and 22D FoM-optimized structures.

\section{Multi-Fidelity Terahertz Optimization Protocols}
\label{app:mfbo}

In the G938 4-layer THz study (Sec.~\ref{sec:thz}), all four layer thicknesses vary within $\pm 0.45$~nm at fixed nominal bias $F = 24.3~\kVcm$ and $T_e = T_{\mathrm{lat}} = 200$~K with self-consistent Hartree--Poisson feedback, passband $71.4\,\um \pm 12\%$ ($[3.749, 4.771]$~THz), and threshold $g_{\mathrm{th}} = 15.5~\cmInv$. Multi-fidelity optimization couples a low-fidelity SCBA-NEGF tier (L1: $m = 3$, $\Delta E = 0.8$~meV) with a high-fidelity tier (L2: $m = 6$, $\Delta E = 0.4$~meV) via a multi-output Gaussian process, while every delivered candidate is independently verified at $m = 6$, $\Delta E = 0.2$~meV. Two cost-budget protocols are benchmarked in Table~\ref{tab:g938}: a $12\times$ nominal-utility protocol over 10 paired trials with relative tier costs $(c_0, c_1, c_2) = (0.08, 1.0, 12.0)$ and total cost budget $C_{\max} = 120.0$, and a $3.5\times$ robust protocol over 5 paired trials with $(c_0, c_1, c_2) = (0.05, 1.0, 3.5)$, $C_{\max} = 42.0$, and explicit MBE thickness-robustness evaluation at $\sigma_t = 0.10$~nm.

All six strategies enforce the identical passband and threshold feasibility constraints: \emph{Single-fidelity BO} queries only L2; \emph{Low-fidelity-only BO} optimizes solely on L1 before final $0.2$~meV verification; \emph{Fixed multi-fidelity BO} uses a predetermined L1-screening-to-L2-promotion schedule; \emph{Geometric multi-fidelity BO} selects fidelity dynamically via cost-normalized mutual information over a geometric kernel; \emph{Physics-informed multi-fidelity BO} augments the geometric kernel with static Hamiltonian descriptors; and \emph{Shortlisted multi-fidelity BO} restricts mutual-information fidelity selection to a top-8 constrained-expected-improvement shortlist (plus already-evaluated L1 candidates) while accounting for simulated L0 descriptor overhead $c_0$. In Table~\ref{tab:g938}, $U_{\mathrm{all}}$ (in $\cmInv$) denotes the unconditional mean verified $0.2$~meV in-band peak gain across all trials, assigning $0~\cmInv$ whenever a trial fails to deliver a feasible design.

\section{Electrothermal CW Model and Optical Waveguide Analysis}
\label{app:cw}

Bai $4.6\,\um$ CW self-heating $L$--$I$--$V$ characteristics are obtained by solving the steady-state thermal balance together with the cavity threshold and optical-extraction relations~\cite{rigrod1965saturation,evans2006investigation},
\begin{align}
  T_{\mathrm{act}} &= T_{\mathrm{sink}} + R_{\mathrm{th}} \left[ |J(F, T_{\mathrm{act}})| V(F) - P_{\mathrm{opt}} \right]_+, \label{eq:cw_temp} \\
  g_{\mathrm{th}} &= \frac{\alpha_w + \alpha_m}{\Gamma}, \label{eq:cw_gth} \\
  P_{\mathrm{opt}} &= \eta_m N_p \frac{\hbar\omega}{e}\,|J(F, T_{\mathrm{act}})| \left[ 1 - \frac{g_{\mathrm{th}}}{g_{\mathrm{in}}(F, T_{\mathrm{act}})} \right]_+, \label{eq:cw_popt}
\end{align}
where $\eta_m = \alpha_m / (\alpha_w + \alpha_m)$ is the mirror-extraction fraction, $V(F) = N_p F L_p$ ($N_p = 40$ periods), $T_{\mathrm{sink}} = 300$~K, and $(g_{\mathrm{in}}, J)$ are bilinearly interpolated on the converged $19 \times 10$ SCBA-NEGF grid strictly within $T_{\mathrm{act}} \in [280, 460]$~K. Both cavities use mirror loss $\alpha_m = 5.0~\cmInv$: matched-$\mathrm{TM}_0$ ($\Gamma = 0.7567$, $\alpha_w = 2.59~\cmInv$, $g_{\mathrm{th}} = 10.03~\cmInv$) and default-ridge ($\Gamma = 0.65$, $\alpha_w = 7.0~\cmInv$, $g_{\mathrm{th}} = 18.46~\cmInv$). Equation~\eqref{eq:cw_popt} assumes unity internal injection and radiative quantum efficiency (an upper-bound extraction limit); because $P_{\mathrm{opt}}$ is subtracted from Joule dissipation in Eq.~\eqref{eq:cw_temp}, actual devices with lower internal efficiency experience larger self-heating and lower $R_{\mathrm{th,max}}$ than this idealized bound. One-dimensional dielectric $\mathrm{TM}_0$ (Beck) and Drude Au/Au double-metal $\mathrm{TM}_0$~\cite{williams2003terahertz} (G938, $10\,\um$ GaAs core, $0.8\,\um$ metal cladding, temperature-independent Drude constants) waveguide modes are computed with \qwsim{}'s optical eigenmode solver.

\section*{Code and Data Availability}

The \qwsim{} open-source framework will be released in a permanent public repository upon publication.

\clearpage
\onecolumngrid
\makeatletter
\let\@hangfrom@section\orig@hangfrom@section
\let\@sectioncntformat\orig@sectioncntformat
\@removefromreset{equation}{section}
\def\theequation@prefix{}
\makeatother
\setcounter{page}{1}
\renewcommand{\thepage}{S\arabic{page}}
\setcounter{section}{0}
\setcounter{figure}{0}
\setcounter{table}{0}
\setcounter{equation}{0}
\renewcommand{\thesection}{S\arabic{section}}
\renewcommand{\thefigure}{S\arabic{figure}}
\renewcommand{\thetable}{S\arabic{table}}
\renewcommand{\theequation}{S\arabic{equation}}
\renewcommand{\theHsection}{S\arabic{section}}
\renewcommand{\theHfigure}{S\arabic{figure}}
\renewcommand{\theHtable}{S\arabic{table}}
\renewcommand{\theHequation}{S\arabic{equation}}

\begin{center}
{\large\bfseries Supplementary Information:\\[3pt]
QWSim: An Open-Source Framework for Quantum Transport and Operating-Domain Inverse Design of Quantum Cascade Lasers}\\[10pt]
{\normalsize Shengguo Yang,$^{1,2,3,*}$ Xiaoxuan He,$^{1,*}$ Jinzhe Zeng,$^{1,4,2,3,\dagger}$ and Qiangqiang Gu$^{1,2,3,\ddagger}$}\\[6pt]
{\small\itshape
$^{1}$School of Artificial Intelligence and Data Science, University of Science and Technology of China, Hefei 230026, China\\
$^{2}$Suzhou Institute for Advanced Research, University of Science and Technology of China, Suzhou 215123, China\\
$^{3}$Suzhou Big Data \& AI Research and Engineering Center, Suzhou 215123, China\\
$^{4}$State Key Laboratory of Precision and Intelligent Chemistry, University of Science and Technology of China, Hefei 230026, China}\\[4pt]
{\footnotesize $^{*}$These authors contributed equally to this work. \quad $^{\dagger}$\texttt{jinzhe.zeng@ustc.edu.cn} \quad $^{\ddagger}$\texttt{guqq@ustc.edu.cn}}
\end{center}
\vspace{8pt}

\section{Numerical safeguards, current conservation, and scope of the checks}

\begin{figure}[htbp]
  \centering
  \includegraphics[width=\textwidth]{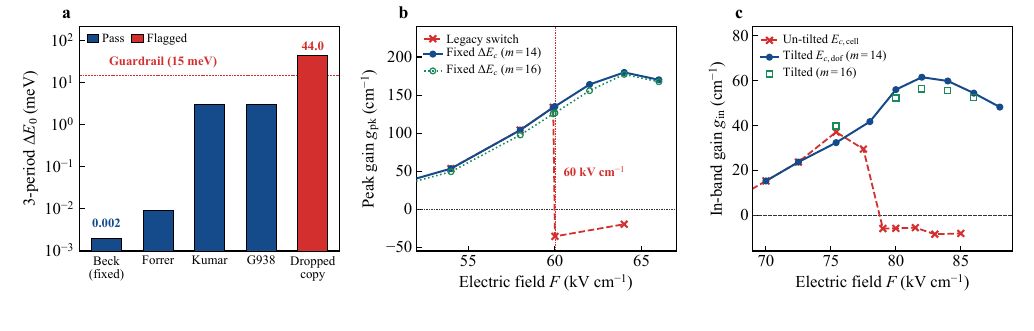}
  \caption{\textbf{Three numerical failure modes relevant to automated searches.} \textbf{(a)}~Three-period eigenstate translation-symmetry check identifying loss of a nearly degenerate periodic state copy (``Dropped copy'') prior to orthogonality-aware deduplication. \textbf{(b)}~Barrier-offset regime routing ($\Delta E_c \ge 0.70$~eV) eliminates a spurious gain discontinuity caused by switching basis solvers at a fixed field on Beck $9.1\,\um$. \textbf{(c)}~Tilted conduction-band-edge Wannier--Stark bracketing restores high-bias continuity in deep strain-balanced wells on Bai $4.6\,\um$. These safeguards address implementation artifacts and cannot calibrate absolute experimental current or gain.}
  \label{fig:S1}
\end{figure}

Automated inverse design regularly visits extreme layer-thickness combinations where naive periodic basis construction can produce artificial gain spikes or collapses. Figure~\ref{fig:S1} illustrates the three numerical failure modes mitigated by \qwsim{}'s basis-reliability safeguards: missing near-degenerate periodic eigenstate copies caught by three-period translation-symmetry checks (Fig.~\ref{fig:S1}a), a fixed-bias gain discontinuity caused by switching basis solvers on Beck $9.1\,\um$ (Fig.~\ref{fig:S1}b), and high-bias eigensolver discontinuities in deep strain-balanced wells on Bai $4.6\,\um$ eliminated by tilted conduction-band-edge Wannier--Stark bracketing (Fig.~\ref{fig:S1}c).

\begin{figure}[htbp]
  \centering
  \includegraphics[width=\textwidth]{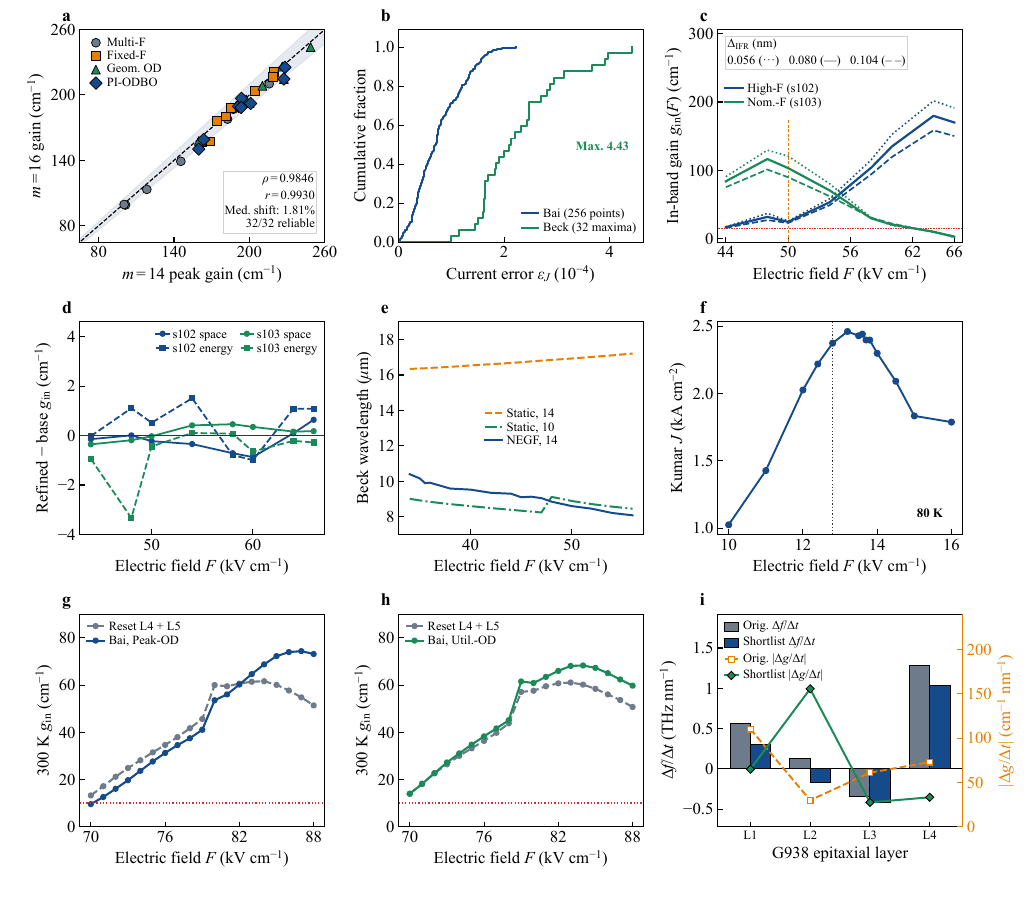}
  \caption{\textbf{Resolution, scattering, and single-structure controls.} \textbf{(a)}~In-band gain for each optimized Beck design at its own 14-mode maximizing field, recomputed at that same field with 16 modes. The shaded region spans $\pm 5\%$ around identity. \textbf{(b)}~Empirical cumulative distributions of current-conservation residuals $\varepsilon_J$. The 32 Beck values are each a maximum over eight verification fields; the 256 Bai values are individual points from an independent verification sweep (spanning $m = 14, 16$ and Hartree--Poisson on/off checks). \textbf{(c)}~In-band gain of the high-field (s102) and nominal-field (s103) Beck designs at three interface-roughness amplitudes; the dotted horizontal line marks the $15.79~\cmInv$ threshold. \textbf{(d)}~Changes in in-band gain upon independently refining the spatial and energy meshes. \textbf{(e)}~Beck static transition selection as a function of the number of retained states per period. \textbf{(f)}~Simulated Kumar current density $J(F)$ at 80~K ($T_e = 110$~K) with the nominal field ($12.8~\kVcm$) marked. \textbf{(g,~h)}~Bai controls restoring the L4 well and L5 barrier together. \textbf{(i)}~Signed frequency and absolute gain secants across a $\pm 0.20$~nm thickness perturbation for the original G938 design and a representative shortlisted multi-fidelity design (``Shortlist'', Trial~4). This single-trial sensitivity plot is descriptive; Fig.~6f of the main text evaluates all five paired trials.}
  \label{fig:S2}
\end{figure}

For every SCBA-NEGF evaluation, internal current conservation between the left ($J_L$) and right ($J_R$) interperiod current operators is monitored via the relative residual
\begin{equation}
  \varepsilon_J = \frac{|J_L + J_R|}{\max(|J_L|, |J_R|)},
  \label{eq:epsJ}
\end{equation}
defined as zero at zero applied bias. For all 32 optimized Beck designs, the Spearman and Pearson correlation coefficients between 14-mode and 16-mode peak gains are $0.9846$ and $0.9930$ (Fig.~\ref{fig:S2}a), with median and maximum relative changes of $1.81\%$ and $6.69\%$. This single-field basis check does not establish invariance of the optimizing field or the full domain integral at 16 modes. The largest recorded Beck current-conservation residual is $\varepsilon_J = 4.43\times 10^{-4}$ (Fig.~\ref{fig:S2}b), while the median and maximum Bai residuals are $7.05\times 10^{-5}$ and $2.22\times 10^{-4}$ against a self-consistency stopping tolerance of $0.03$. Current conservation serves strictly as an internal numerical consistency check.

\section{Threshold current, static transition selector, and spectral references}

To extract the isothermal threshold current density of the Beck structure, we determine the field at which the sampled unrestricted material gain crosses $15.79~\cmInv$ on the rising branch, interpolating both field and current with the same linear weight. The scan spans $32$--$40.5~\kVcm$ in steps of $0.5~\kVcm$ across seven lattice temperatures using the prescribed Beck cavity threshold without adjustment to match measured current. The experimental benchmark comes from Beck \emph{et~al.}~\cite{beck2002continuous} (Fig.~4 and accompanying text), using the measured pulsed value of $3.10~\kAcm$ at 292~K; the rightmost column of Table~\ref{tab:S1} evaluates their published pulsed fit $0.560\exp(T/171)$ (with $T$ in kelvin), though the plotted temperature range need not coincide with the original fit interval.

\begin{table}[htbp]
\caption{Isothermal Beck threshold-current benchmark against the published pulsed fit of Ref.~\cite{beck2002continuous}.}
\label{tab:S1}
\begin{ruledtabular}
\begin{tabular}{rrrr}
Lattice $T$ (K) & Crossing $F$ ($\kVcm$) & Calculated $J$ ($\kAcm$) & Published fit ($\kAcm$) \\
\hline
280 & 34.899 & 4.354 & 2.879 \\
292 & 35.346 & 4.808 & 3.089 \\
300 & 35.738 & 5.172 & 3.237 \\
310 & 36.207 & 5.613 & 3.432 \\
320 & 36.701 & 6.091 & 3.638 \\
330 & 37.241 & 6.640 & 3.857 \\
340 & 37.786 & 7.181 & 4.090 \\
\end{tabular}
\end{ruledtabular}
\end{table}

An unweighted linear fit of $\ln J_{\mathrm{th}}$ against $T$ over these seven simulated points yields an effective characteristic temperature $T_0 = 119.5$~K, compared with $171$~K for the published pulsed fit. Differences in temperature range, cavity losses, and thermal assumptions limit interpretation of this slope comparison; the reported $4.30~\kAcm$ CW measurement at 292~K includes self-heating and is excluded.

In the static three-band $\bm{k}\cdot\bm{p}$ calculation, the dipole matrix in the subband eigenbasis is $z_{\mathrm{sub}} = \bm{V} z_0 \bm{V}^{\mathrm{T}}$ (where $\bm{V}$ is the orthogonal transformation from the periodic RRS basis to the subband basis and $z_0$ is the RRS position operator), and the static transition selector chooses the subband pair $(u, l)$ maximizing squared dipole matrix element within the configured target energy window $\mathcal{W}_{\mathrm{target}}$ ($[70, 400]$~meV for mid-IR and $[8, 30]$~meV for THz),
\begin{equation}
  (u, l) = \arg\max_{\substack{u > l,\; \Delta E_{ul} > 10^{-4}\,\mathrm{eV} \\ \Delta E_{ul} \in \mathcal{W}_{\mathrm{target}}}} \left|(z_{\mathrm{sub}})_{ul}\right|^2, \qquad \Delta E_{ul} = E_u - E_l.
  \label{eq:selector}
\end{equation}
For Beck at $50~\kVcm$, Eq.~\eqref{eq:selector} selects $8.89\,\um$ with 10 retained modes and jumps to $16.93\,\um$ with 14 modes (Fig.~\ref{fig:S2}e), reflecting a switch to a larger-dipole pair ($|z_{ul}| = 5.20$~nm) while the $8.86\,\um$ radiative transition ($|z_{ul}| = 2.83$~nm) remains present in the eigenvalue spectrum.

For the Kumar THz structure at $T_{\mathrm{lat}} = 80$~K ($T_e = 110$~K), the $3.90$~THz benchmark is a published experimental emission frequency~\cite{kumar2009186k} with no matched internal field assigned to the calculation (Table~\ref{tab:S2}). The minor nonmonotonic jitter in nominal peak gain near $13.5$--$14.0~\kVcm$ (Fig.~2e of the main text) stems from discrete energy-bin alignment at the nominal $\Delta E \approx 0.8$~meV mesh as the narrow THz gain peak shifts across grid points; refining the energy step to $0.2$~meV with parabolic sub-grid peak interpolation smooths the spectral shift (Table~\ref{tab:S2}), while the underlying transport current density $J(F)$ peaks smoothly near $13.2~\kVcm$ (Fig.~\ref{fig:S2}f).

\begin{table}[htbp]
\caption{Kumar emission frequencies (THz) across electric field at $T_{\mathrm{lat}} = 80$~K ($T_e = 110$~K). The nominal-transport column uses the sampled maximum on a mesh of approximately $0.8$~meV, whereas the refined-transport column uses a nominal $0.2$~meV step and parabolic interpolation of the largest peak between 2 and $6.5$~THz. These controls establish the sign of the detuning at the nominal field without resolving its microscopic origin.}
\label{tab:S2}
\begin{ruledtabular}
\begin{tabular}{rrrr}
$F$ ($\kVcm$) & Static & Nominal transport & Refined transport \\
\hline
12.8 & 3.859 & 3.110 & 3.193 \\
13.2 & 3.985 & 3.463 & 3.550 \\
13.5 & 4.077 & 3.690 & 3.810 \\
13.6 & 4.108 & 3.862 & 3.890 \\
13.7 & 4.137 & 3.888 & 3.971 \\
13.8 & 4.166 & 4.060 & 4.052 \\
14.0 & 4.224 & 4.260 & 4.221 \\
\end{tabular}
\end{ruledtabular}
\end{table}

\section{Bias-rank reversal under one-at-a-time perturbations}

The high-field (s102) and nominal-field (s103) Beck designs were evaluated at $44$, $48$, $50$, $54$, $58$, $60$, $64$, and $66~\kVcm$. We integrated the positive part of the $7.832$--$9.968\,\um$ in-band gain above $15.79~\cmInv$ by trapezoidal quadrature (the 45-field integrals reported in the main text use a finer field spacing). Independent variations of rms interface-roughness height at fixed correlation length ($9$~nm), spatial grid spacing, or target energy grid spacing are summarized in Table~\ref{tab:S3}.

\begin{table}[htbp]
\caption{Integrated above-threshold utilities ($\Uunit$) for the high-field (s102) and nominal-field (s103) Beck designs under one-at-a-time scattering and mesh perturbations. Mesh entries are target spacings; the realized energy step adjusts slightly to match the voltage drop per period.}
\label{tab:S3}
\begin{ruledtabular}
\begin{tabular}{rrrrr}
RMS height (nm) & Spatial step (nm) & Energy step (meV) & High-field (s102) & Nominal-field (s103) \\
\hline
0.056 & 0.10 & 3.50 & 1711.0 & 1120.5 \\
0.080 & 0.10 & 3.50 & 1495.4 & 976.8 \\
0.104 & 0.10 & 3.50 & 1298.4 & 847.2 \\
0.080 & 0.05 & 3.50 & 1489.2 & 979.6 \\
0.080 & 0.10 & 1.75 & 1505.2 & 962.3 \\
\end{tabular}
\end{ruledtabular}
\end{table}

The gain ordering at $50~\kVcm$ reverses at $64~\kVcm$ in all five rows, with the two designs peaking at $64$ and $48~\kVcm$, respectively. While absolute gain remains sensitive to interface roughness, these perturbations preserve the rank reversal; simultaneous parameter variations, alternative scattering kernels, and the full optimization ensemble were not tested here.

\section{Layer restoration at fixed bias protocols}

For the Bai $4.6\,\um$ designs, we restored layers L4 and L5 to their original thicknesses ($4.30$ and $1.30$~nm) while fixing the other 20 thicknesses in each candidate, and evaluated the 300~K in-band gain curve over $70$--$88~\kVcm$ in $1~\kVcm$ steps with 14 modes (Figs.~\ref{fig:S2}g and~\ref{fig:S2}h). With a material threshold of $10.03~\cmInv$, the integrated excess gains for restored versus optimized structures are $610.24$ versus $628.86~\Uunit$ in the Peak-selected background, and $626.54$ versus $698.10~\Uunit$ in the Utility-selected background. This joint restoration alters period length alongside local confinement.

For the G938 THz designs, only the doped phonon/injector well L4 ($15.00$~nm nominal, confining the lower laser and injector states while the $7.50$~nm well L2 confines the upper laser state) is modified in each paired control (Table~\ref{tab:S4}), evaluated at $24.3~\kVcm$, $T_e = T_{\mathrm{lat}} = 200$~K, six modes, self-consistent Hartree--Poisson feedback, and $0.2$~meV nominal energy resolution without thickness perturbations (simulated end-to-end MBE success in Fig.~6d of the main text is a separate perturbation analysis). The local frequency secants for L4 across a $\pm 0.20$~nm step are $+1.281$ and $+1.036~\mathrm{THz\,nm}^{-1}$ for the original and representative shortlisted multi-fidelity designs, with corresponding absolute gain secants of $73.0$ and $33.3~\mathrm{cm}^{-1}\,\mathrm{nm}^{-1}$ (Fig.~\ref{fig:S2}i).

\begin{table}[htbp]
\caption{Paired doped phonon/injector well L4 restoration controls corresponding to Fig.~6f of the main text. The reset L4 thickness is $15.00$~nm; frequencies are in THz and peak gains in $\cmInv$.}
\label{tab:S4}
\begin{ruledtabular}
\begin{tabular}{rrrrrr}
Trial & Optimized L4 (nm) & Reset freq.\ & Optimized freq.\ & Reset gain & Optimized gain \\
\hline
1 & 15.42 & 3.578 & 4.029 & 115.02 & 79.89 \\
2 & 15.45 & 3.370 & 3.917 & 105.60 & 65.89 \\
3 & 15.43 & 3.514 & 3.937 & 146.94 & 108.29 \\
4 & 15.42 & 3.621 & 3.998 & 55.08 & 49.62 \\
5 & 15.39 & 3.519 & 3.908 & 141.79 & 111.84 \\
\end{tabular}
\end{ruledtabular}
\end{table}

\section{Default scattering parameters and benchmark structure provenance}

To ensure full reproducibility of all \qwsim{} simulations without hidden per-device adjustments, Table~\ref{tab:S5} lists the fixed system-level material, interface-roughness, and screening defaults applied across the five benchmark stacks, and Table~\ref{tab:S6} documents the literature provenance and modeling idealizations of each preset. In particular, all GaAs-substrate THz presets inherit a uniform material-family default alloy-disorder composition factor $x_{\mathrm{alloy}} = 0.15$ (even for the $\mathrm{Al}_{0.35}\mathrm{Ga}_{0.65}\mathrm{As}$ barriers of G938), with $x_{\mathrm{alloy}}$ applied globally to the mode inverse participation ratio (including binary GaAs wells); ionized-impurity screening uses the hybrid wavevector $q_s = \max(q_{\mathrm{2D}}, q_{\mathrm{3D}})$ evaluated from the doped region thickness (mid-IR) or full period length (THz); and the G938 preset models the $15.0$~nm doped phonon/injector well with uniform $3.0 \times 10^{16}~\mathrm{cm}^{-3}$ volume doping (preserving the $4.5 \times 10^{10}~\mathrm{cm}^{-2}$ sheet density) rather than the published $3/3/9$~nm localized modulation-doping profile ($1.5 \times 10^{17}~\mathrm{cm}^{-3}$ in the $3$~nm doped slice)~\cite{khalatpour2023enhanced}.

\begin{table}[htbp]
\caption{Fixed system-level scattering, interface-roughness, and screening parameters used across the five \qwsim{} benchmark stacks. System-independent acoustic-phonon and alloy-disorder defaults are $\Xi_d = 7.0$~eV, $\rho = 5500~\mathrm{kg\,m}^{-3}$, $v_s = 4700~\mathrm{m\,s}^{-1}$, $V_{\mathrm{alloy}} = 0.5$~eV, and $\Omega_0 = 0.0504~\mathrm{nm}^3$.}
\label{tab:S5}
\footnotesize
\begin{ruledtabular}
\begin{tabular}{lrrrrrrrrr}
Stack & Substrate & $\hbar\omega_{\mathrm{LO}}$ (meV) & $\varepsilon_s$ & $\varepsilon_\infty$ & $m_\parallel/m_0$ & $x_{\mathrm{alloy}}$ & $\Delta_{\mathrm{IFR}}$ (nm) & $\Lambda_{\mathrm{IFR}}$ (nm) & $n_{\mathrm{core}}$ \\
\hline
Beck $9.1\,\um$ & InP & 34.0 & 13.9 & 11.6 & 0.043 & 0.48 & 0.08 & 9.0 & 3.25 \\
Bai $4.6\,\um$ & InP & 34.0 & 13.9 & 11.6 & 0.043 & 0.48 & 0.08 & 6.0 & 3.20 \\
G938 ${\approx}4.0$~THz & GaAs & 36.0 & 12.9 & 10.9 & 0.067 & 0.15 & 0.08 & 8.0 & 3.60 \\
Kumar $3.9$~THz & GaAs & 36.0 & 12.9 & 10.9 & 0.067 & 0.15 & 0.08 & 8.0 & 3.60 \\
Forrer comb & GaAs & 36.0 & 12.9 & 10.9 & 0.067 & 0.15 & 0.08 & 8.0 & 3.60 \\
\end{tabular}
\end{ruledtabular}
\end{table}

\begin{table}[htbp]
\caption{Literature provenance and modeling idealizations for the five \qwsim{} benchmark presets.}
\label{tab:S6}
\footnotesize
\setlength{\tabcolsep}{4pt}
\begin{ruledtabular}
\begin{tabular}{llp{3.3cm}p{4.95cm}}
Stack & Material system & \raggedright Primary references & \raggedright Provenance and modeling notes \tabularnewline
\hline
Beck $9.1\,\um$ & $\mathrm{In}_{0.53}\mathrm{Ga}_{0.47}\mathrm{As}/\mathrm{In}_{0.52}\mathrm{Al}_{0.48}\mathrm{As}$ & \raggedright Beck \emph{et~al.}~\cite{beck2002continuous} & \raggedright 22-layer lattice-matched active--injector stack ($N_p = 35$). \tabularnewline
Bai $4.6\,\um$ & $\mathrm{In}_{0.669}\mathrm{Ga}_{0.331}\mathrm{As}/\mathrm{Al}_{0.638}\mathrm{In}_{0.362}\mathrm{As}$ & \raggedright Bai \emph{et~al.}~\cite{bai2008room,bai2010quantum}; Ref.~\cite{pierscinska2021indepth} & \raggedright 22-layer strain-balanced $4.6\,\um$ family template ($N_p = 40$). \tabularnewline
G938 ${\approx}4.0$~THz & $\mathrm{GaAs}/\mathrm{Al}_{0.35}\mathrm{Ga}_{0.65}\mathrm{As}$ & \raggedright Khalatpour \emph{et~al.}~\cite{khalatpour2023enhanced} & \raggedright 4-layer direct-phonon design; uniform L4 doping ($3\times 10^{16}~\mathrm{cm}^{-3}$). \tabularnewline
Kumar $3.9$~THz & $\mathrm{GaAs}/\mathrm{Al}_{0.15}\mathrm{Ga}_{0.85}\mathrm{As}$ & \raggedright Kumar \emph{et~al.}~\cite{kumar2009186k} & \raggedright 6-layer diagonal resonant-phonon design ($N_p = 180$). \tabularnewline
Forrer comb & $\mathrm{GaAs}/\mathrm{Al}_{0.15}\mathrm{Ga}_{0.85}\mathrm{As}$ & \raggedright Forrer \emph{et~al.}~\cite{forrer2021selfstarting} & \raggedright Approximate 8-layer broadband comb preset; no single line ref. \tabularnewline
\end{tabular}
\end{ruledtabular}
\end{table}

\section{Summary of verification and control calculations}

The supplementary validation and counterfactual control suite comprises 368 fixed-structure SCBA-NEGF calculations executed with the same \qwsim{} material and scattering parameters as the main study: 53 bias and temperature validation sweeps, 48 interface-roughness perturbation points, 126 isothermal Beck threshold-current evaluations, 48 spatial and energy mesh-refinement checks, 7 refined-mesh Kumar spectral checks, 76 Bai well--barrier restoration sweeps, and 10 G938 phonon-well restoration controls. Because this total includes repeated controls across matched structures, it reflects computational verification volume rather than an independent statistical sample size. Every calculation converged and satisfied both the bound-subspace and three-period translation-symmetry reliability checks.

\end{document}